\documentclass[
aps,
prd,
twocolumn,
amsmath,
amssymb,
nofootinbib,
]{revtex4-2}

\usepackage{graphicx}
\usepackage{gensymb}
\usepackage{booktabs}
\usepackage{siunitx}
\usepackage{physics}
\usepackage{xfrac}
\usepackage{placeins}
\usepackage{lmodern}
\usepackage{multirow}
\usepackage{hyperref}  

\newcommand{\fnl}{f_{\rm NL}^{\rm loc}}
\newcommand{\ccl}{\texttt{CCL}}

\newcommand{\healpix}{\texttt{HealPix}}
\newcommand{\sigmacal}{\sigma_{\text{cal}}}
\newcommand{\sigmaebvdiff}{\sigma_{\Delta {\rm E(B-V)}}}
\newcommand{\fsky}{f_{\rm sky}}

\begin{document}

\title{Forecasting Robust Primordial Non-Gaussianity Constraints from SPHEREx Tomography in the Presence of Angular Systematics}
\author{Nathan Olson}
 \affiliation{Berkeley Center for Cosmological Physics, Department of Physics, UC Berkeley, CA 94720, USA}

\author{Noah Weaverdyck} 
\affiliation{Lawrence Berkeley National Laboratory, 1 Cyclotron Road, Berkeley, CA 94720, USA}
 \affiliation{Berkeley Center for Cosmological Physics, Department of Physics, UC Berkeley, CA 94720, USA}

\date{\today}

\begin{abstract}
Local-type primordial non-Gaussianity ($\fnl$) imprints a scale-dependent bias in galaxy clustering and is a target for large-scale structure surveys like SPHEREx.
Forecasts show that much of the constraining power comes from galaxies with poor photometric redshifts and on the largest angular scales, precisely where redshift-distribution modeling and angular imaging systematics are hardest to control. We forecast $\fnl$ constraints from a conservative tomographic analysis of simulated SPHEREx samples that uses only angular autopower spectra for which modeling is more robust, while marginalizing over cosmology and uncertainties in galaxy bias, redshift nuisance parameters and magnification bias. 
We vary redshift binning choices and find that constraints saturate at $\sigma(\fnl)\simeq 2.3$ with only 2--3 redshift bins per sample for the case without angular systematics. We then estimate how errors in Galactic extinction maps can bias constraints, using the difference between the commonly used SFD dust map and the recent one released by the DESI collaboration as a test case. At current levels these errors threaten to bias $\fnl$ by many times its statistical uncertainty. We investigate ways to mitigate this bias through scale cuts and masking, but at the cost of statistical degradation to $\sigma(\fnl)\approx 4$--$13$. Retaining the largest scales requires extinction-induced galaxy density fluctuations below $\sim 0.15\%$ rms, more than an order of magnitude below the current SFD--DESI discrepancy. This provides a concrete calibration target for SPHEREx and future surveys.
\end{abstract}

\maketitle

\section{Introduction}\label{sec:intro}
The measurement of primordial non-Gaussianity (PNG) is a key target for upcoming cosmological surveys as detecting it would provide invaluable information about the physics of the early universe. Cosmic inflation is the leading theory for the rapid exponential expansion of the cosmos in the early Universe, generating nearly Gaussian fluctuations in the matter density field that grew through gravitational collapse into the Large-Scale Structure (LSS) that we now observe \cite{baumann2012tasilecturesinflation}. Deviations from Gaussianity in the primordial matter density field depend on (and therefore can be used to probe) the physics of the fields in the early universe \cite{meerburg2019primordial}. These deviations can be parameterized and measured both in the statistical distribution of fluctuations in the Cosmic Microwave Background (CMB) and in the galaxy density field. While the CMB has provided the most stringent constraints so far \cite{planckPNG}, its ability to further improve is fundamentally limited by cosmic variance.

Galaxy surveys commonly probe PNG through the bispectrum, the Fourier transform of the three-point correlation function of the galaxy density field, and through the scale-dependent bias that PNG introduces into galaxy clustering. The scale-dependent bias is particularly sensitive to local-type non-Gaussianity, whose amplitude is set by $\fnl$. On large scales the galaxy overdensity traces the matter overdensity through the linear bias $b(z)$, and when $\fnl \neq 0$ this bias acquires a scale-dependent correction $b(z) \rightarrow b(z) + \Delta b(k,z)$ \cite{scale_dependent_bias, Slosar:2008hx, Dalal:2007cu}, with

\begin{equation}\label{eqn:fnlbias}
\Delta b(k,z) = b_\phi \fnl \frac{3\Omega_{m}H_{0}^{2}}{2c^2k^{2}D(z)T_{\delta}(k)}\frac{g(\infty)}{g(0)},
\end{equation}

where $\Omega_m$ is the present-day matter density and $H_0$ is the Hubble constant.  $D(z)$ is the linear growth function normalized to $D(0)=1$, which encodes the redshift evolution of density perturbations, and $g(z)=(1+z)D(z)$ is the growth suppression factor. This ensures our constraints on $\fnl$ match the normalization conventionally used by CMB experiments. The matter transfer function $T_{\delta}(k)$ accounts for the growth of the matter density perturbations through epochs of respective radiation and matter domination; for the purposes of computing Eq.~\ref{eqn:fnlbias}, we make the approximation $T_{\delta}(k)=1$ which is an excellent approximation at low $k$ where Eq.~\ref{eqn:fnlbias} is non-negligible. 
We assume the universality relation $b_\phi=2\delta_{c}(b(z)-p)$ with $p=1$ and where  $\delta_c \simeq 1.686$ is the critical overdensity for spherical collapse. This assumes that halos form from a universal mass function with a sharp mass threshold and that the tracer occupies halos in a manner determined solely by halo mass \cite{Slosar:2008hx}. This choice is common in $\fnl$ forecasts and enables direct comparison with prior SPHEREx and LSS literature \cite{SPHEREx_main, de2017next}, but hydrodynamical and N-body simulations have shown that $p$ can deviate from unity for realistic galaxy samples depending on the tracer's assembly history, concentration, etc. and so care must be taken when interpreting its numerical value \cite{Barreira:2020ekm, Lazeyras:2022koc, Sullivan:2023qjr}.

The $\Delta b(k,z)$ correction from Eq.~\ref{eqn:fnlbias} introduces a distinct $k^{-2}$ dependence such that the $\fnl$ signal is strongest on large scales (small $k$). The signal also tends to increase at high redshift, where  $D(z)$ is small and $b$ is larger, such that large-area, high redshift galaxy samples maximize sensitivity to $\fnl$. 

Achieving $\sigma(\fnl) \sim \mathcal{O}(1)$ will enable differentiation between current prospective models of inflation \cite{de2017next}, including the number of fields and their interactions \cite{meerburg2019primordial}. The SPHEREx satellite survey \cite{SPHEREx_main} launched in March 2025 intends to constrain $\fnl$ through mapping LSS over 75\% of the sky. Early forecasts have predicted $\sigma(\fnl)\lesssim 1$ from SPHEREx using the combined 3D power spectrum and bispectrum \cite{SPHEREx_main}, but are predicated on assumptions that may be challenging to fulfill in practice. Among these are the assumption of Gaussian object-level photo-$z$ uncertainties and negligible spatial variation in the galaxy selection function due to local observing conditions, dust, varying zero-point calibrations, etc. The latter, which we'll refer to interchangeably as \textit{angular systematics} or \textit{LSS systematics}, can particularly affect large scales of the galaxy power spectrum and are thus especially important to mitigate for a robust detection of $\fnl$ with the galaxy power spectrum \cite{PNG_DESI, huterer2013calibration, weaverdyck2021mitigating}. 

In this work we study the ability of a SPHEREx-like survey to constrain $\fnl$ via a tomographic analysis using only the angular galaxy power spectrum. This represents a conservative (albeit plausible) scenario where the object-level photo-$z$ statistics are too complicated to be adequately modeled in the standard 3D modeling framework, especially for the galaxies that contain most of the $\fnl$ information which have photo-$z$ uncertainties of $\sigma_z/(1+z)\gtrsim 0.03$ \cite{SPHEREx_main}\footnote{Using a spherical Fourier-Bessel (SFB) basis to separate angular and radial models across scales \cite{Grasshorn_Gebhardt_2021, Wen_2025, bruton2026demonstratingusesphericalfourier} offers a potentially promising middle-ground between typical 3D real or Fourier space analyses and more lossy tomographic angular ones.} 

The paper is outlined as follows: in Sec.~\ref{sec:modeling} we describe our modeling framework; in Sec.~\ref{sec:binning} we explore different redshift binning schemes to understand where the information content lies and guide an optimal bin configuration for a tomographic SPHEREx survey; in Sec.~\ref{sec:systematics} we investigate the impact of angular systematics on $\fnl$ constraints, in particular those arising from current uncertainties in dust extinction corrections, and different approaches to mitigate them.

\section{Modeling Framework}\label{sec:modeling}
\subsection{Galaxy Clustering}

Photometric imaging surveys observe galaxies on the celestial sphere using a small number of photometric filters, resulting in galaxy samples with high angular precision but only coarse radial information encoded as the object-level photometric redshifts $p(z)$. We therefore work with the angular power spectrum, denoted \( C_\ell \), which is the harmonic transform of the two-point angular correlation function of the galaxy overdensity field.

The galaxy overdensity can be written as 
\begin{align}
\delta_g &\equiv \frac{N_g(\hat{\mathbf{n}})}{\bar{N}_g} - 1\\
        &= \sum_{\ell=2}^{\infty}\sum_{m=-\ell}^{\ell}a_{\ell m}Y_{\ell m}(\hat{\mathbf{n}}).
\end{align}
where $N_g(\hat{\mathbf{n}})$ is the number density of galaxies in a direction \( \hat{\mathbf{n}} \) on the sky and $\bar{N}_g$ the average galaxy density of the sample across the footprint. In the second line the contrast is written as a sum of spherical harmonics, which can be related to the angular power spectrum for tracers $A$ and $B$ as 
\begin{equation}
\langle a^A_{\ell m} a^{B*}_{\ell' m'} \rangle = C_\ell ^{AB}\delta_{\ell \ell'} \delta_{m m'}.
\end{equation}

The angular power spectrum can be related to 3D matter fluctuations as \cite{CCL_paper}:
\begin{equation}
C_\ell^{AB} = 4\pi \int_0^{\infty} \frac{dk}{k}\mathcal{P}_{\Phi}(k) \Delta^A_\ell(k) \Delta^B_\ell(k) ,
\end{equation}
where $\mathcal{P}_{\Phi}(k)$ is the dimensionless power spectrum of primordial curvature perturbations \cite{Planck:2018jri}
and $\Delta^A_\ell(k)$ \& $\Delta^B_\ell(k)$ are number count transfer functions for each respective tracer. These transfer functions include contributions from galaxy density fluctuations \cite{fang2020beyond}, which we assume are linearly related to dark matter fluctuations and which are modulated by the redshift selection kernel $N(z)$, as well as contributions from
redshift-space distortions (RSDs) \cite{kaiser1987clustering,hamilton1998linear}
and magnification bias, which depends on the faint-end slope of the luminosity function and accounts for the effect of gravitational lensing on observed galaxy counts \cite{bartelmann2001weak,bellomo2020beware}. We do not include relativistic effects, though as constraints shrink to $\sigma(\fnl)\lesssim1$ these become significant \cite{Lukens_2026}.

In tomographic analyses, the galaxy sample is typically divided into redshift bins, with each bin treated as a separate tracer. In this work, we consider only the angular auto-power spectra within each bin when forecasting constraints on \(\fnl\); cross-power spectra between bins enter only through the covariance matrix. Including the cross-power spectra in our data vector for $\fnl$ constraints would add information, but also depends sensitively on the tails of the redshift distributions where bins overlap as well as accurate and precise characterization of galaxy bias evolution in these tails. It will be difficult to understand these well enough to confidently leverage the information for $\fnl$, so we conservatively leave out the cross-power spectra from our datavector.

\begin{figure}[htbp!]
    \centering
    \includegraphics[width=1\linewidth]{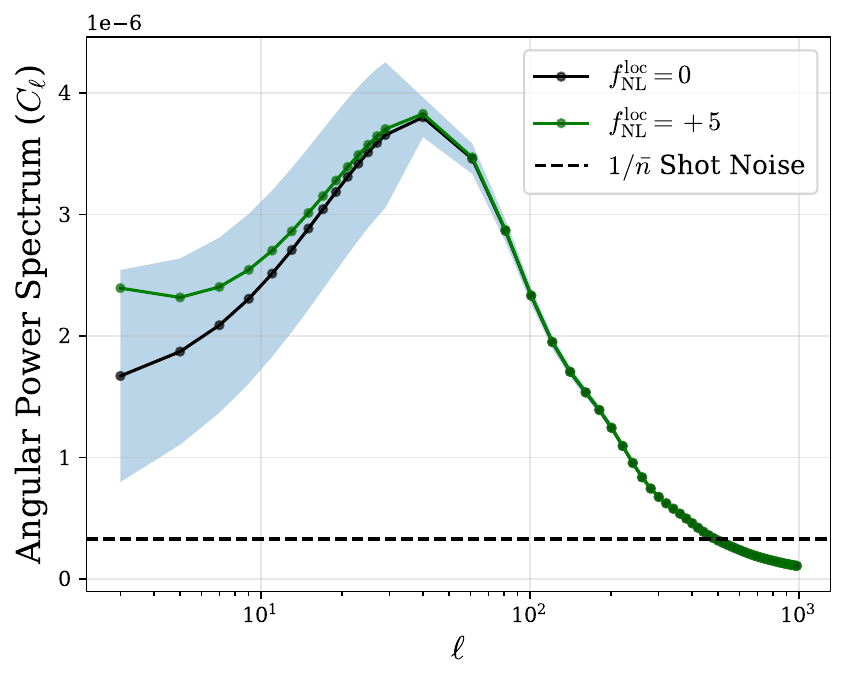}
    \caption{Impact of $\fnl$ on the angular power spectrum of a single redshift bin of a simulated SPHEREx-like survey ($\bar{z}=1.3$, $\tilde{\sigma}_z = 0.1$). Shading indicates 1-$\sigma$ Gaussian errors on the binned power spectrum (points). Primordial non-Gaussianity has the largest effect on large scales (low $\ell$).}
    \label{fig:Cell_fNL_effect}
\end{figure}

The effect of the PNG bias correction (Eq.~\ref{eqn:fnlbias}) is most prominent at large scales (low multipoles), as shown in Fig.~\ref{fig:Cell_fNL_effect}.

This is particularly impactful in the auto-power spectra of high-redshift, high-bias galaxy populations. 
However, accurately modeling and extracting this signal requires careful treatment of survey systematics and of the redshift distribution.

\FloatBarrier

\subsection{Simulated SPHEREx Survey}\label{sec:spherex}
We design a SPHEREx-like galaxy clustering survey using the Core Cosmology Library (\ccl) \cite{CCL_paper} and public SPHEREx simulations\footnote{\url{https://github.com/SPHEREx/Public-products}} \cite{SPHEREx_main}, which provide simulated galaxy number densities and linear galaxy bias values for several galaxy subsamples and a set of redshift bins. The five subsamples are selected based on photometric redshift precision \cite{SPHEREx_main}, each labeled by its maximum redshift uncertainty \(\tilde{\sigma}_z \equiv \sigma(z) / (1+z)\). The five subsamples correspond to \(\tilde{\sigma}_z = \{0.003,0.01,0.03,0.1,0.2\} \). 
For each subsample we fit the discrete values provided by the simulations to a generalized gamma distribution for the redshift distributions (Eq.~\ref{eq:nz}) and use a cubic spline interpolation for the linear bias ($b(z)$), which enables us to vary the choice of redshift bins and parameterize uncertainty in the linear galaxy bias relations.
Specifically, for each subsample we perform a weighted least-squares fit of its galaxy number counts to
\begin{equation}\label{eq:nz}
    N(z) = A\frac{z^{d-1}}{z_0^{d}}\exp[-(z/z_0)^{\beta}],
\end{equation}
solving for \(A,d,z_0,\) and \(\beta\).

\begin{figure*}
    \centering
    \includegraphics[width=\linewidth]{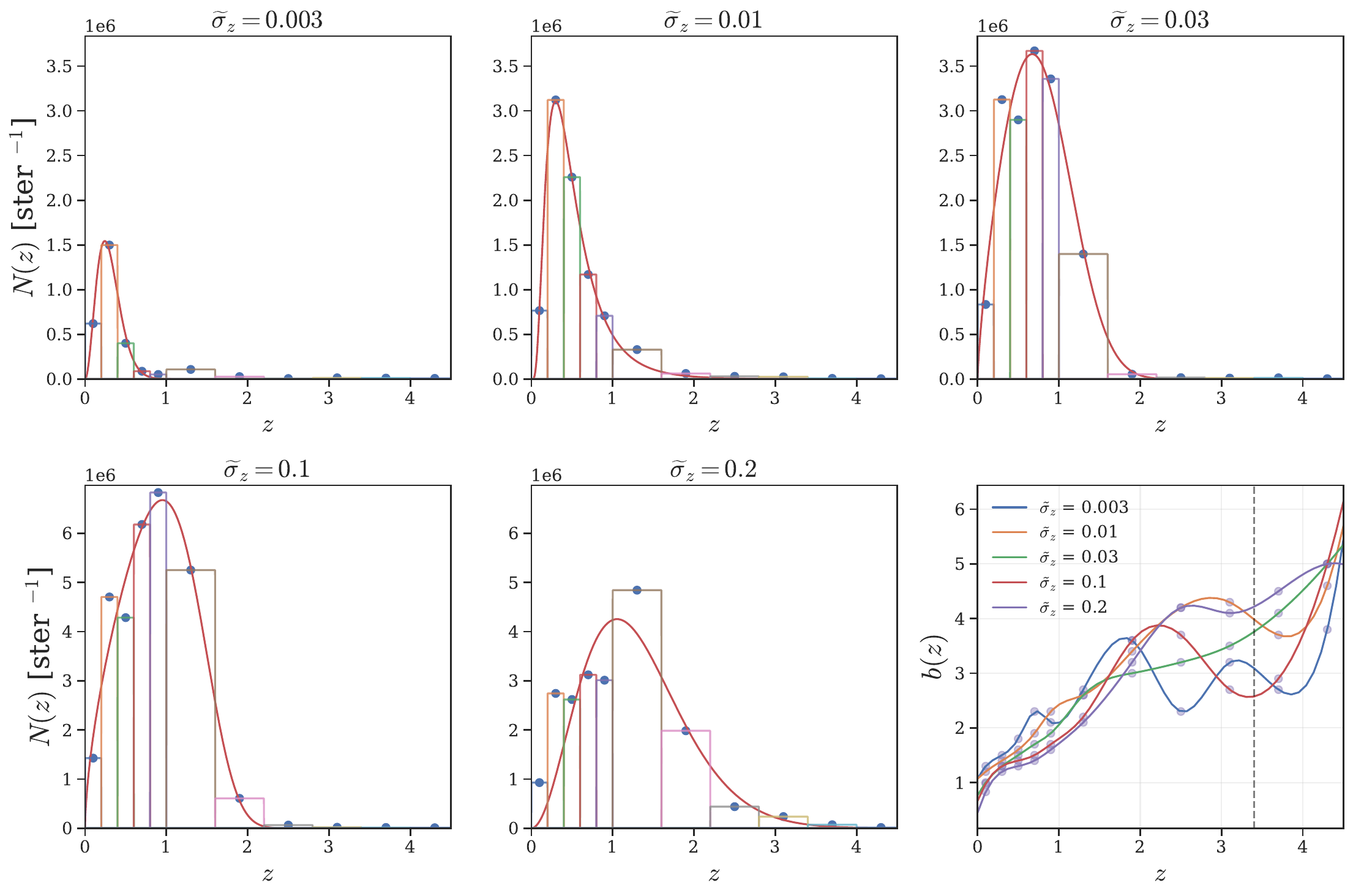}
    \caption{Parametrized galaxy number densities and interpolated galaxy bias model for each subsample.
    \textit{First five panels:} Angular number density $N(z)$ for subsamples with
    $\widetilde{\sigma}_z = \{0.003, 0.01, 0.03, 0.1, 0.2$\}. The red curve is the best-fit
    parametrization. \textit{Bottom right:} Interpolated galaxy bias $b(z)$ for each subsample. The dashed
    vertical line indicates the maximum redshift bin edge we use.}
    \label{fig:fitted_Nzs_and_bias}
\end{figure*}

The simulations provide comoving number densities $\bar{n}_V$ in units of $[h/\mathrm{Mpc}]^{3}$ for each redshift bin. To fit Eq.~\ref{eq:nz}, we convert these to angular densities by multiplying by the comoving volume per steradian of each bin. Writing the comoving distances to the bin edges as $\chi_{\rm min}$ and $\chi_{\rm max}$ (in Mpc), integrating $dV = \chi^2\,d\chi\,d\Omega$ gives
\begin{equation}
    N(z) = \,\bar{n}_V\,h^3\frac{\chi_{\rm max}^3 - \chi_{\rm min}^3}{3}
\end{equation}
galaxies per steradian, and we assume $h=0.7$.
For galaxy bias, we perform a cubic spline interpolation between the reported $b(z)$ values, as shown in  Fig.~\ref{fig:fitted_Nzs_and_bias}.

From the fitted parent distribution $N^{\rm par}_q(z)$ of each subsample $q$ (Eq.~\ref{eq:nz}), we can define arbitrary tomographic bins, with the redshift distribution of bin $A$ given by
\begin{equation}
    N_A(z) = \int_{z_A^{\rm min}}^{z_A^{\rm max}} dz'\,
    N^{\rm par}_q(z')\, p_A(z \mid z'),
\end{equation}
where $q$ is the subsample to which bin $A$ belongs and $z'$ is the photometric redshift. The
integration limits impose a top-hat selection on $z'$, and
\begin{equation}
    p_A(z \mid z') = \frac{1}{\sqrt{2\pi}\,\sigma_z^{(A)}}
    \exp\!\left[-\frac{(z-z')^2}{2\big(\sigma_z^{(A)}\big)^2}\right]
\end{equation}
is a Gaussian describing the scatter between true and photometric redshift, with width
$\sigma_z^{(A)} = \tilde{\sigma}_z^{(q)}\,(1+\bar{z}_A)$ evaluated at the bin center $\bar{z}_A$.

Note that we index tomographic bins by $A = 1, …, N_{\rm bin}$ across all bins of all subsamples as each bin functions as a tracer, with the subsample which includes $A$ defining the parent distribution $N^{\rm par}_q(z)$, galaxy bias $b_q(z)$, and photo-$z$ scatter $\tilde{\sigma}_z^{(q)}$.

Because the Gaussian kernel extends below $z=0$, we multiply each
$N_A(z)$ by a cosine apodization that brings it smoothly to zero at $z=0$, with widths $\Delta z_{\rm low} = \{0.03, 0.05, 0.1, 0.15, 0.17\}$ for the five subsamples in order of increasing $\tilde{\sigma}_z$. For the $\tilde{\sigma}_z = 0.2$ subsample we apply a similar apodization of width $\Delta z_{\rm high} = 1$  at high redshift, since the broad kernel otherwise spreads the highest bins well beyond the redshift range of the parent distribution. These widths were chosen by eye but have little effect beyond suppressing the tails.

\begin{figure*}
    \centering
    \includegraphics[width=.9\linewidth]{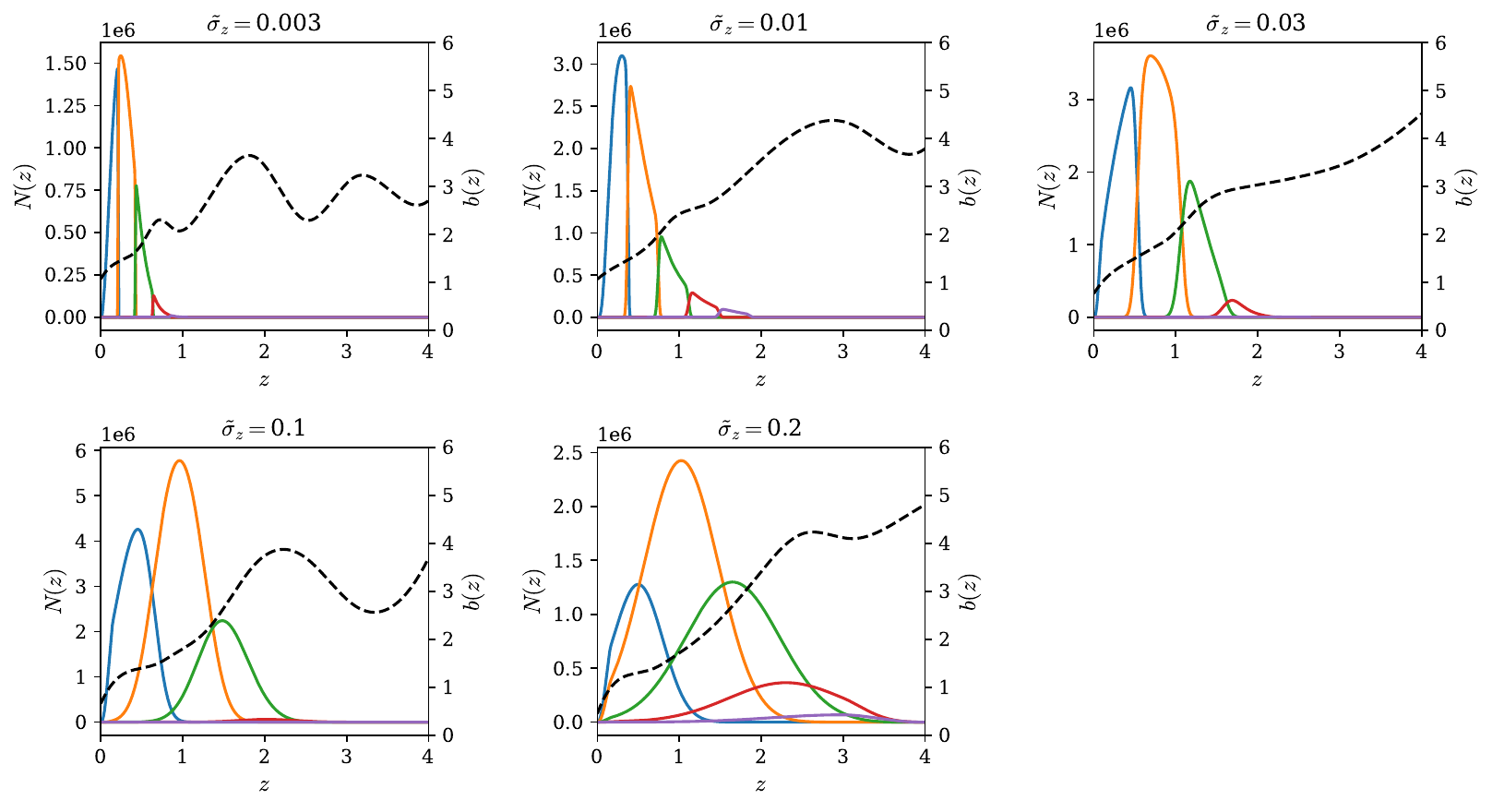}
    \caption{Assumed redshift distributions (solid colored curves) and galaxy bias (dashed black) for our modeled SPHEREx samples with five redshift bins per sample. The samples with higher photo-$z$ error extend to higher redshift and provide the bulk of the constraining power for $\fnl$ (Sec.~\ref{sec:binning}).}
    \label{fig:convolved_Nzs_bzs}
\end{figure*}

We use \ccl{} to create galaxy number count tracers for each bin and compute their auto and cross-power spectra. 
We use scales down to $k_{max} = 0.2h/{\text{Mpc}}$. This choice does not significantly affect our constraints on \(\fnl\), which come primarily from low $k$ modes. We convert from $k_{\text{max}}$ to $\ell_{max}^{(A)}$ for  redshift bin $A$ using the Limber approximation
\begin{equation}
\ell_{\rm max}^{(A)} \simeq k_{\rm max} \ \chi(\bar{z}_{A}),
\end{equation}
where $\chi(\bar{z}_{A})$ is the comoving radial distance evaluated at the mean redshift of bin $A$. For each bin we evaluate \(C_{\ell}\) from \(\ell = 2\) to \(\ell_{\text{max}}^{(A)}\). We bin in \(\ell\) with $\Delta \ell = 2$ from \(\ell=2\) to 30 and $\Delta \ell=20$ from \(\ell=30\) to \(\ell_{\text{max}}^{(A)}\). Table~\ref{tab:lmax} shows calculated $\ell_{max}$ values for the most and least precise redshift subsamples, using five evenly spaced tomographic bins.

\begin{table}[h!]
\centering
\caption{$\ell_{\max}$ values given for the smallest and largest \(\tilde{\sigma}_z\) subsamples, using five evenly spaced redshift bins per subsample bounded by \(z=0\) and \(z = 3.5 \times\bar{z}^{(q)}\) for subsample \(q\).}
\begin{tabular}{c|ccccc}
& \multicolumn{5}{c}{{$\ell_{\max}$}} \\
& \multicolumn{5}{c}{Bin number} \\
{Subsample} & {1} & {2} & {3} & {4} & {5} \\
\hline
{$\tilde{\sigma}_z = 0.003$}
& 61 & 181 & 281 & 361 & 441 \\
{$\tilde{\sigma}_z = 0.2$}
& 181 & 461 & 661 & 781 & 881 \\
\hline
\end{tabular}
\label{tab:lmax}
\end{table}

We include contributions from RSD and magnification bias. For the latter, we estimate a redshift-dependent magnification bias $s(z)$ from a $z<22.2$ magnitude-limited galaxy sample from DESI Legacy Surveys DR9 galaxy counts (see Appendix~\ref{sec:sz} for details), which we use for all subsamples. We use the FKEM method\footnote{We use $\texttt{fkem\_chi\_min} =  10^{-5}$ and $\texttt{fkem\_Nchi} = 2048$ as arguments for the integration so as to achieve convergence for the angular power spectra in \ccl{}.} \cite{FKEM_nonlimber} in \ccl{} to compute the full non-limber integration for all $\ell$.  We then use the Fisher matrix formalism to forecast constraining power on \(\fnl\).

\subsection{Forecasting Constraints with Fisher Formalism}\label{sec:fisher}
The Fisher formalism is an efficient way of estimating model parameter uncertainties. By assuming the likelihood distribution $\mathcal{L}$ in the model parameters $p_i$ is a multivariate Gaussian about its peak, one can calculate the Fisher information matrix \cite{albrecht2009findings}:

\begin{equation}
     F_{ij} = \left\langle -\frac{\partial^2\ln{\mathcal{L}}}{\partial p_i \partial p_j} \right\rangle
\end{equation}
The matrix measures how sharply the likelihood function is curved about its maximum. A larger curvature means the data contains more information about the cosmological parameters and as such they can be constrained more precisely. For measurements of the angular power spectrum, the Fisher matrix can be expressed as
\begin{equation}\label{fishmat}
    F_{ij} = \sum_{\ell} \frac{\partial \mathbf{C}_{\ell}}{\partial p_i} \mathbf{Cov}^{-1} \frac{\partial \mathbf{C}_{\ell}}{\partial p_j},
\end{equation}
where $\mathbf{C}_{\ell}$ is a vector of angular autopower spectra for all redshift bins across the five subsamples, evaluated at $\ell$. $\mathbf{Cov}^{-1}$ is the inverse covariance matrix between angular power spectra, where we assume Gaussian covariance on the $C_{\ell}$s \cite{HutererTextbook}:
\begin{equation}
    \mathbf{Cov}\left[C_{\ell}^{AA},C_{\ell  }{^{BB}}\right] = \frac{2}{(2\ell+1)f_{\text{sky}}\Delta\ell} \left(\tilde{C}_{\ell}^{AB}\right)^2.
    \label{eqn:CovarianceCalc}
    \end{equation}

\begin{figure}[h!]
    \centering
    \includegraphics[width=\linewidth]{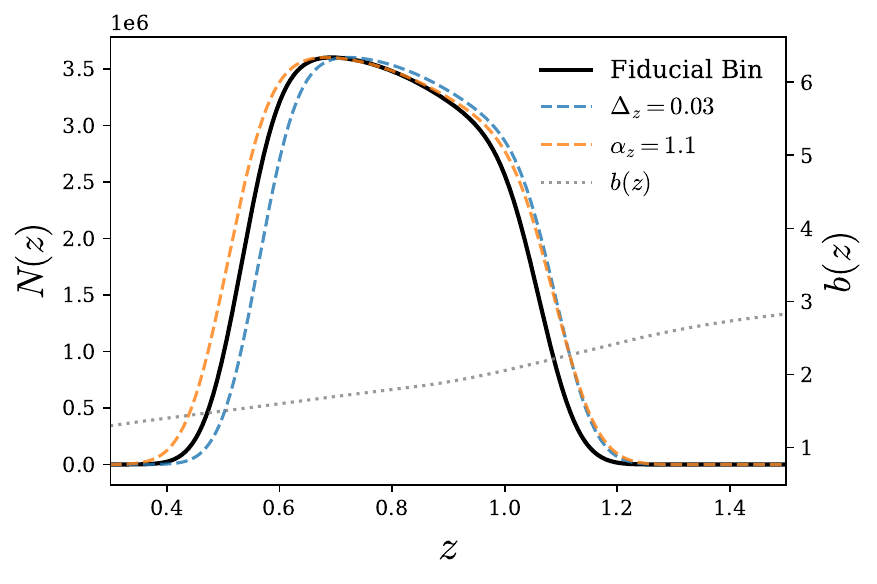}
    \caption{The effects of the shift and stretch parameters on a single convolved redshift bin (\(\tilde{\sigma_z} = 0.03\), \(\bar{z} = 0.79\)). A positive \(\Delta_{z}^{(A)}\) value shifts the bin to higher redshift, and an \(\alpha_{z}^{(A)}\) value greater than one stretches the bin's shape.}
    \label{fig:Nz_nuis_effects}
\end{figure}

$f_{\text{sky}}$ is the fraction of the sky covered by the experiment (which for SPHEREx is 0.75), $\Delta \ell$ is the width of the $\ell$ bin, and the auto power spectra (when $A=B$) includes shot noise contributions $\sfrac{1}{\bar{n}^{(A)}}$, where \(\bar{n}^{(A)}\) is the angular number density of galaxies (with units of \([ster^{-1}]\)) in redshift bin $A$:
\begin{equation}
    \tilde{C}_\ell^{AB} = C_\ell^{AB} + \frac{\delta_{AB}}{\bar{n}^{(A)}}.
\end{equation}
$p_i$ runs over the cosmological parameters \(\left[\Omega_c,\Omega_b,h,\sigma_8,n_s,w_0,w_a,\fnl\right]\). We additionally incorporate uncertainty in the linear galaxy bias with multiplicative bias parameters $\alpha_{b}^{(A)}$ for each bin, uncertainty in photometric redshift systematics with parameters $\Delta_{z}^{(A)}$ that shift redshift bins translationally as well as parameters $\alpha_{z}^{(A)}$ that stretch/squeeze the redshift bins \cite{porredon2022dark}. These effects of the shift and stretch parameters are shown for the \(\tilde{\sigma}_z=0.03\), \(\bar{z}=0.79\) redshift bin in Fig.~\ref{fig:Nz_nuis_effects}. Lastly, we marginalize over uncertainty in the magnification bias of each bin with shift parameters $\Delta s_z^{(A)}$, which add to the magnification bias $s(z)$ in each bin, and assume a Gaussian prior of $\Delta{s}_z=0\pm0.02$ \cite{mag_param_prior}. We additionally tested the effects of placing priors on the redshift-bin shift and stretch nuisance parameters and on the spectral index \(n_s\), finding that these added priors lead to an approximately \(7\%\) reduction in \(\sigma(\fnl)\). Since the effect is relatively small, we do not include these additional priors in our analysis.

We numerically evaluate the derivatives of $C_{\ell}$ by generating power spectra with small perturbations in the parameters around their fiducial values. Fiducial parameter values and step sizes for use in calculating the two-sided numerical derivatives are given in Table \ref{param_vals_steps}. We have verified that results are insensitive to reasonable variations in the step sizes around our fiducial choices.

The resulting Fisher matrix yields the best possible constraints on model parameters given a set of data, as calculated by the Cramer-Rao inequality which gives the lower bound for error on a parameter:
\begin{equation}
    \sigma(p_i) \geq 
    \begin{cases}
    \sqrt{(F^{-1})_{ii}} & \text{(marginalized)} \\
    1/\sqrt{F_{ii}} & \text{(unmarginalized)}
    \end{cases}
    \label{eqn:sigma_eqn}
\end{equation}

Marginalized constraints account for correlations between parameters by letting them communicate through the matrix inverse, and are therefore more conservative and realistic than unmarginalized ones, which assume all other parameters are known perfectly \cite{coe2009fisher}. Henceforth, all reported parameter errors are assumed to be marginalized over the rest of the parameters unless otherwise specified.

\begin{table}[h!]
\centering
\caption{Fiducial values and step sizes for cosmological and nuisance parameters.}
\begin{tabular}{ccc}
\toprule
\textbf{Parameter ($p_i$)} & \textbf{Fiducial Value} & \textbf{Step Size ($\Delta p_i$)} \\
\midrule
$\Omega_c$         & 0.25   & $\pm1\%$ \\
$\Omega_b$         & 0.05   & $\pm1\%$ \\
$h$                & 0.67   & $\pm1\%$ \\
$\sigma_8$         & 0.81   & $\pm1\%$ \\
$n_s$              & 0.96   & $\pm1\%$ \\
$w_0$              & -1.0   & $\pm0.1$ \\
$w_a$              & 0      & $\pm0.1$ \\
$\fnl$             & 0      & $\pm1$ \\
\midrule
$\alpha_{b}^{(A)}$              & 1    & $\pm0.05$ \\
$\Delta_{z}^{(A)}$   & 0    & $\pm0.01$ \\
$\alpha_{z}^{(A)}$ & 1    & $\pm0.05$ \\
$\Delta s_z^{(A)}$              & 0  & $\pm0.02$ \\
\bottomrule
\end{tabular}
\label{param_vals_steps}
\end{table}

\section{Redshift Binning and Information Content}\label{sec:binning}
\begin{figure}[h!]
    \centering
    \includegraphics[width=\linewidth]{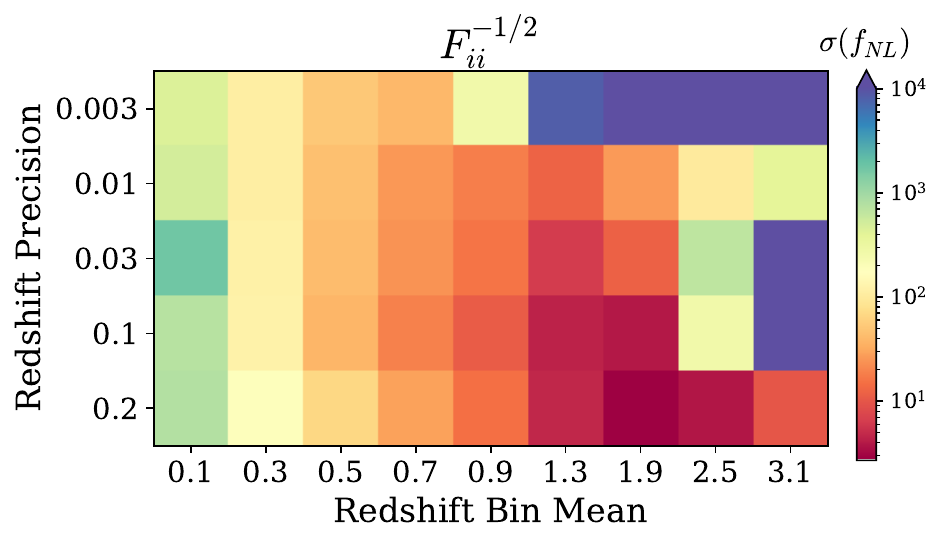}
    \caption{Unmarginalized constraints on $\fnl$ from each bin in each subsample, taken individually. Note that bins are not all independent.}
    \label{fig:unmarg_uncerts}
\end{figure}

We begin by examining how constraining power on $\fnl$ varies across redshift and subsample. Picking the same bin edges that SPHEREx used in their simulations \cite{SPHx_github}, we investigate the amount of unmarginalized constraining power per redshift bin and per photometric-redshift-accuracy subsample (defined by maximum values of \(\tilde{\sigma}_z\)). Figure \ref{fig:unmarg_uncerts} shows the result, making it clear that the lowest-precision subsamples contain the most constraining power on \(\fnl\) because they contain more galaxies at high redshift where the PNG signal is strongest. At the highest redshifts, uncertainties increase significantly in several subsamples due to large shot noise from the low number density of galaxies in these bins, while constraining power is also small at low redshift where the PNG signal is weak.

When combining bins and subsamples, we must account for the cross-correlation so as to not double-count information in our forecasts. While we have neglected using the cross-powers in the data-vector because of modeling uncertainty, we still include them in the off-diagonals of the covariance in Eq.~\ref{eqn:CovarianceCalc} for all of our forecasts.

The choice of redshift binning plays a crucial role in determining the constraining power of a tomographic analysis. Binning too coarsely risks diluting cosmological signals by averaging over redshift evolution, while overly fine binning increases shot noise and makes the analysis more sensitive to systematic effects. An optimal binning scheme must strike a balance between maximizing sensitivity to scale-dependent bias and maintaining robustness against systematics.

\begin{figure}[h!]
    \centering
    \includegraphics[width=\linewidth]{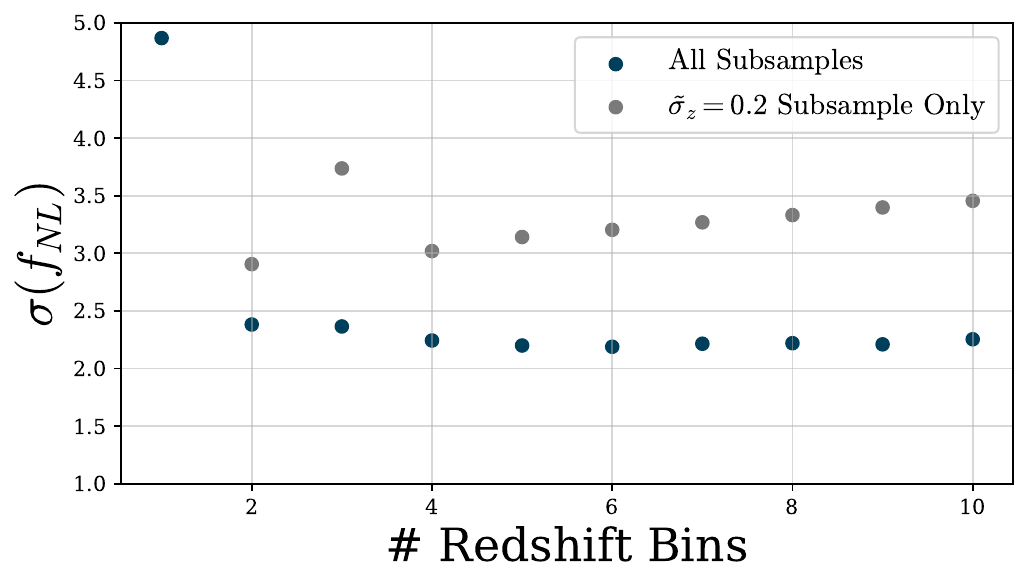}
    \caption{
        Marginalized \( \fnl \) constraints versus the number of evenly spaced redshift bins. Improvements from increasing bin number quickly plateau as information saturates.}
    \label{fig:constraints_even_skew}
\end{figure}

To explore this tradeoff, we vary the number of redshift bins for each photometric-accuracy subsample and assess the resulting constraints on \( \fnl \). We use evenly spaced redshift bins bounded by $z_{\text{min}}=0$ and $z_{\text{max}}=3.5 \times \bar{z}^{(q)}$, where $\bar{z}^{(q)}$ is the mean redshift of subsample $q$,  and with $N_A(z)$ determined as described in Sec.~\ref{sec:spherex}.
Figure \ref{fig:constraints_even_skew} summarizes the dependence of marginalized uncertainties in \( \fnl \) on the number of bins, combining constraints from all subsamples. We find that beyond two to three bins, increasing the number of bins yields only modest improvements in constraints, with the constraints plateauing at \(\sigma (\fnl) \simeq 2.3\). We also explored the impact of non-uniform binning schemes that were wider or narrower at varying redshifts and saw variations in uncertainty on \(\fnl\) of roughly 0.1. 

These results indicate that when subsamples are combined, the precise choices in binning configuration have limited impact on the overall constraining power, which is primarily driven by sample depth in redshift. This suggests that fine-tuning bin placement or number for constraining power for $\fnl$ analyses is likely lower priority than maintaining control of systematics.
With these results in mind, we adopt five evenly spaced redshift bins for each subsample throughout the remainder of this work for simplicity, using the redshift bounds defined above. The resulting bin distributions are shown in Fig.~\ref{fig:convolved_Nzs_bzs}.

\FloatBarrier

\section{Quantifying and Mitigating the Impact of Extinction
Errors}\label{sec:systematics}
\begin{figure}[h!]
    \centering
    \includegraphics[width=\linewidth]{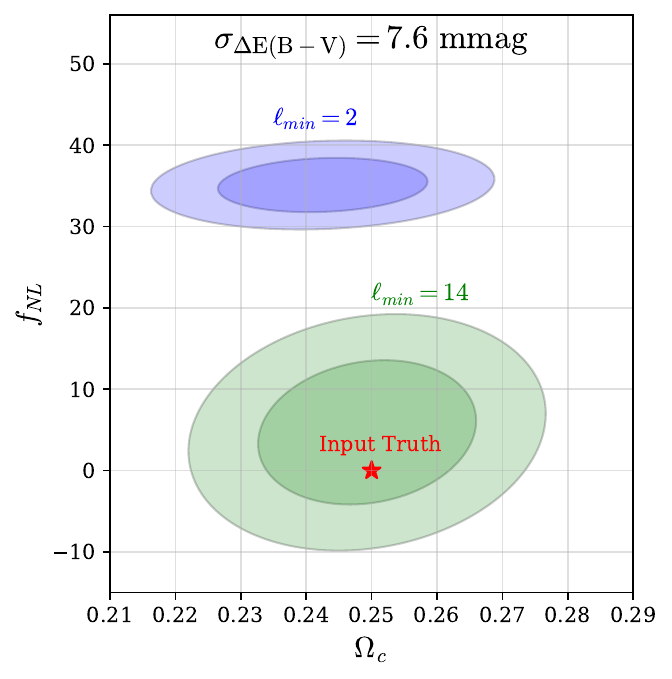}
    \caption{How the \(1\sigma\) \& \(2\sigma\) contours for \(\fnl\) \& \(\Omega_c\) are biased, given \(f_{sky}=0.75\) and a 0.0076 rms error in the extinction map used for dereddening fluxes ($\sim$half the SFD-DESI dust error). This corresponds to a ($\sim1.2\%$) rms error in the galaxy density field for the most \(\fnl\)-constraining redshift bin. Contours are shown for when including all scales (\(\ell_{min} =2\)) and when cutting scales to \(\ell_{min}=14\) where \(\Delta \fnl < \sigma(\fnl)\).}
    \label{fig:bias_ellipses}
\end{figure}

Up to this point, our Fisher forecasts have assumed that the observed galaxy density field faithfully traces the true sky. In practice, wide-area surveys suffer from angular systematics that modulate the observed galaxy number density \cite{huterer2013calibration, weaverdyck2021mitigating}. For galaxy surveys, one of the most important is correcting for reddening from dust \cite{Adame_2025, Bravo_2021}. Galactic dust alters the observed magnitudes and colors of galaxies, resulting in band-dependent extinction that is usually estimated and corrected for using a dust map as a spatial template. There are several ways to construct such dust maps, using e.g. far infrared emission, stellar color excess, or HI emission \cite{Mudur_2023, 2019ApJ...870..120C, chiang2023correctedsfdaccurategalactic}. The SFD map \cite{SFD98_paper} is very commonly used for dereddening, e.g. in DES \cite{bechtol2025darkenergysurveyyear}, and Legacy Survey imaging \cite{2019AJ....157..168D}. If the dust correction has spatially varying errors, the effective selection function of galaxies incurs a spatial dependence, with galaxies coherently scattering into or out of the sample.\footnote{Galaxies can scatter across explicit magnitude or color cuts, or across redshift-bin edges through shifts in their photo-$z$. The latter is usually subtler and harder to measure, see e.g. \cite{DES:2026lhi}.} These spurious fluctuations propagate directly into the measured angular power spectrum and can bias cosmological parameters (Fig.~\ref{fig:bias_ellipses}), and therefore achieving robust constraints on $\fnl$ requires characterizing and mitigating them. Following a similar approach to \citet{huterer2013calibration}, we forecast biases on $\fnl$ induced by calibration errors in the dust map used for dereddening.

\subsection{Estimating angular systematics from dust map calibration errors}
To quantify the amplitude and scale dependence of these calibration errors, we compare the SFD map with an independent reddening map recently released by the DESI collaboration~\cite{DESI_dustmap}. The SFD map~\cite{SFD98_paper} is commonly used for dereddening, and infers $E(B-V)$ from far-infrared dust emission measured by IRAS and COBE. Converting emission into reddening requires modeling the dust temperature and emissivity. The DESI map instead measures reddening directly from stars observed by DESI, comparing their observed colors with the intrinsic colors predicted from their spectra. At $\texttt{NSIDE}$ 256 ($\sim13.7'$ pixel side length), it covers roughly one third of the sky ($\fsky \approx 0.33$), and has photometric zero-point calibration errors that contribute only $\sim$4\,mmag of error in $E(B-V)$. The disagreement between the two maps is considerably larger, with an rms difference of $\sim$15\,mmag.

\begin{figure}
    \centering
    \begin{minipage}[b]{0.49\textwidth}
        \centering
        \includegraphics[height=5cm]{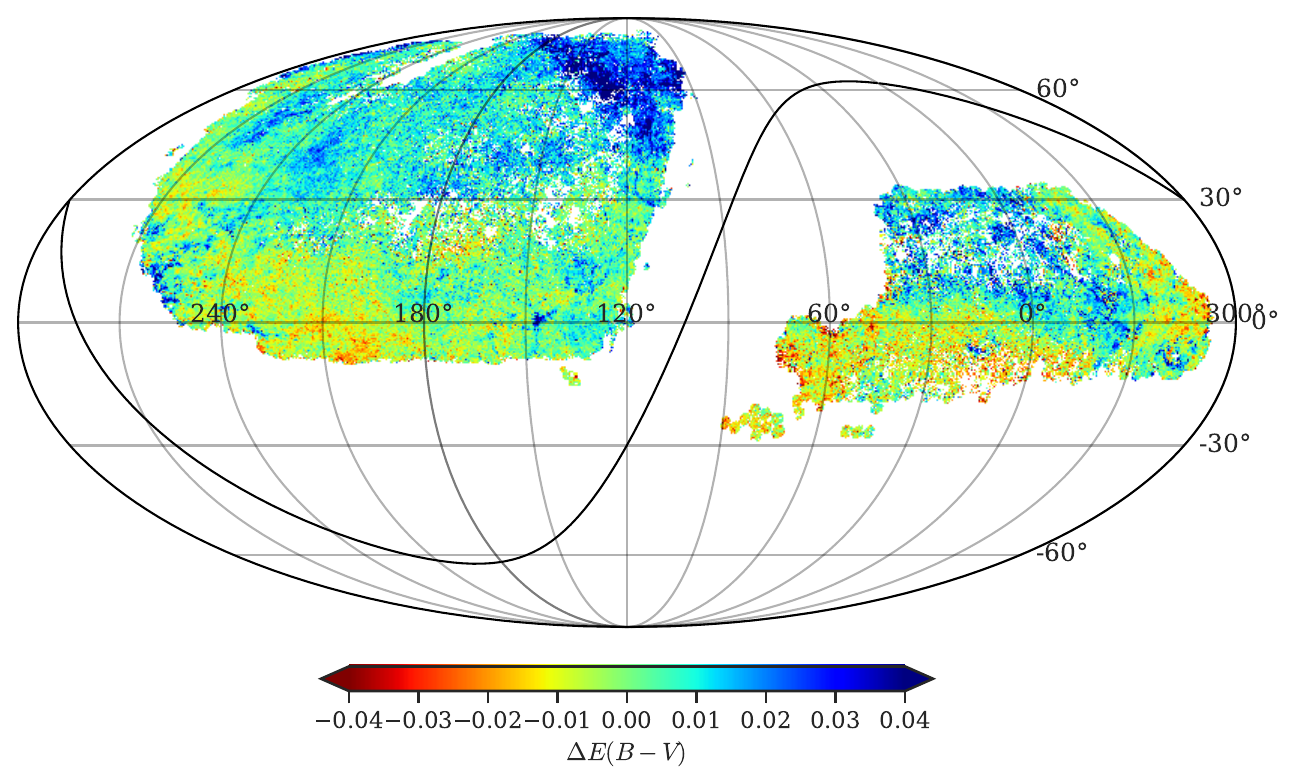}
    \end{minipage}
    \hfill
    \begin{minipage}[b]{0.49\textwidth}
        \centering
        \includegraphics[height=5cm]{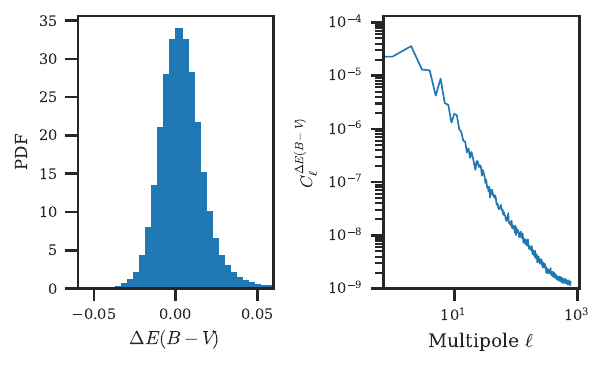}
    \end{minipage}
    \caption{\textit{Top:} Corrections to the SFD reddening map from \citet{DESI_dustmap} in \texttt{NSIDE} 256 pixels. \textit{Bottom left:} Distribution of the map reddening corrections, which are approximately Gaussian. \textit{Bottom right:} Angular power spectrum 
    of the difference map. The spectrum peaks at large scales where the \(\fnl\) signal is strongest.}
    \label{fig:dust_maps}
\end{figure}

We use the difference between the DESI and SFD dust maps, \(\Delta E(B-V)_{\text{fid}}\), as an estimate of the uncertainty in reddening. This difference map contains the regions where the two maps disagree and thus provides a data-driven proxy for the error in extinction correction for current surveys.\footnote{A recent dust reconstruction in the (relatively clean) North Ecliptic Pole using polycyclic aromatic hydrocarbon (PAH) emission from SPHEREx data \citet{lee2026tracinggalacticdustreddening} found $\lesssim7$mmag typical difference with other dust maps, and $\sim11$mmag dispersion across maps, roughly corroborating our choice for typical reddening errors.}

Errors in the extinction correction shift the effective limiting magnitude across the sky, producing fractional fluctuations in the observed galaxy number density in each bin of a magnitude limited survey:
\begin{align}
    \left(\frac{\delta N}{N}\right)_{\text{sys}}\!(\hat{n})
    &= \ln(10)\, s(z)\, \delta m_{\text{max}}(\hat{n}) \nonumber\\
    &= \ln(10)\, s(z)\, R_\lambda\, \Delta E(B-V)(\hat{n}),
    \label{eq:deltasys}
\end{align}
where $s(z)$ is the magnification bias, characterizing the response of the observed log number density to a change in limiting magnitude, and $R_\lambda$ is a band-dependent coefficient that converts the reddening $E(B-V)$ into total extinction (in magnitudes) in band $\lambda$.
We adopt $R_\lambda=1.211$ corresponding to reddening in the Legacy Survey $z$-band, as this is likely the primary band to be used for SPHEREx target selection \cite{huai2026simulating}, and we use an average magnification bias value $\bar{s}_A$ for each redshift bin: 
\begin{equation}
    \bar{s}_A = \int^\infty_0 N_A(z)\ s(z)\ dz.
    \label{eqn:Nz_avg_magbias}
\end{equation}

To first order, the observed power spectrum is then
\begin{equation}\label{eq:clobs}
    C_\ell^{\rm obs} \approx C_\ell^{\rm true} + C_\ell^{\rm cal}
\end{equation}
with the power spectrum of the induced density calibration errors for bin A given by
\begin{equation}
    C_\ell^{{\rm cal}, (A)} = \left[\ln(10)\, \bar{s}_A\, R_\lambda\right]^2 C_\ell^{\Delta E(B-V)}.
\label{eqn:Cl_Cal_and_Cl_EBV}
\end{equation}
As can be seen from the bottom plot of Fig.~\ref{fig:dust_maps}, $C_\ell^{\Delta E(B-V)_{\text{fid}}}$ (and thus $C_\ell^{\rm cal}$) is largest at large scales and so is of particular concern for its potential to bias measurements of $\fnl$.

Because $\bar{s}_A$ is redshift-bin dependent, the same dust error causes different levels of calibration error in the density field, $C_\ell^{\rm cal}$.

In the following sections, we will typically characterize the assumed amplitude of the extinction error via its root-mean-square-error:
\begin{equation}
    \sigmaebvdiff
    = \left(\sum_\ell \frac{2\ell+1}{4\pi}C_\ell^{\Delta E(B-V)}\right)^{1/2},
\label{eqn:Dust_RMScalc}
\end{equation}
which results in associated calibration error amplitudes in redshift bin $A$ of
\begin{equation}
    \sigmacal^{(A)}
    = \left(\sum_\ell \frac{2\ell+1}{4\pi}\, C_\ell^{{\rm cal},(A)}\right)^{1/2}
    = \ln(10)\, \bar{s}_A\, R_\lambda\, \sigmaebvdiff.
\label{eqn:RMScalc}
\end{equation}

As a benchmark, we quote $\sigmacal$ for the bin that contributes most to the $\fnl$ constraint ($\tilde{\sigma}_z = 0.2$, $\bar{z} = 1.7$, $\bar{s} \approx 0.55$). For the fiducial DESI--SFD difference of $\sigmaebvdiff \approx 0.015$, this gives $\sigmacal \approx 0.023$, or a $\sim$2\% rms fluctuation in the observed galaxy density.

\subsection{Dust map biases on $\fnl$}
The Fisher bias formalism provides a linear estimate of the bias in inferred cosmological parameters given a small systematic bias in the data. Given a power spectrum error of $\delta C_{\ell}^{(B)}$ in bin B, the bias \(\Delta p_i\) in a parameter \(p_i\) can be approximated to first order as
\begin{equation}
    \Delta p_{i} = \sum_{j}(F^{-1})_{ij} \sum_{\ell,A,B} \frac{\partial C_{\ell}^{(A)}}{\partial p_j} \ 
    [\textbf{Cov}^{-1}]_{C_{\ell}^{(A)},C_{\ell}^{(B)}} \ 
    \delta C_{\ell}^{(B)},
    \label{eqn:parameter_bias}
\end{equation}
where \(F\) is the Fisher matrix at fiducial cosmology and from Eq.~\ref{eq:clobs}, $ \delta C_{\ell}^{(B)} = C_{\ell}^{{\rm cal},\, (B)}$.

We forecast bias for a range of calibration errors by scaling the variance of the errors while assuming the same shape for the power spectrum:
\begin{equation}
   C_{\ell}^{{\rm cal},\, (B)} = \left(\ln(10) \bar{s}_B R_\lambda\right)^2 \ \left[\frac{\sigma_{\text{target}}^2}{\sigma_{\Delta {\rm E(B-V)\text{fid}}}^2}\right] C_{\ell}^{\Delta E(B-V)_{\text{fid}}}.
\label{eqn:cal_cl_scaling}
\end{equation}

Using this framework, we find that dust-map errors at current levels severely bias \(\fnl\) when no bias mitigation is implemented. 
For our fiducial SPHEREx survey with $\fsky=0.75$ and true $\fnl=0$, the current SFD map error of $\sigma_{\rm target} = \sigma_{\Delta {\rm E(B-V)\text{fid}}} = 15$ mmag gives a strongly biased result of $\fnl  \simeq 144\pm2.3$,  a $\sim60\sigma$ false detection. Note that when $\Delta\fnl > \sigma(\fnl)$, the Fisher bias estimate breaks down and so this should only be taken as an indication that the bias is unacceptable, rather than as a true quantitative estimate.  
If we instead use the smaller DESI dust map with $\fsky=0.33$ and assume that its reddening errors are only from its photometric zero-point errors of $\sigma_{\rm target} = 4$ mmag\footnote{Per Eq.~\ref{eqn:cal_cl_scaling}, we assume the power spectrum is still proportional to $C_\ell^{\Delta E(B-V)_{\rm fid}}$, though the true power spectrum of zero-point errors likely differs.}
we find $\fnl \simeq 10\pm 3.4$, still biased by $\sim3\sigma$.

\begin{figure}[h!]
    \centering
     \includegraphics[width=\linewidth]{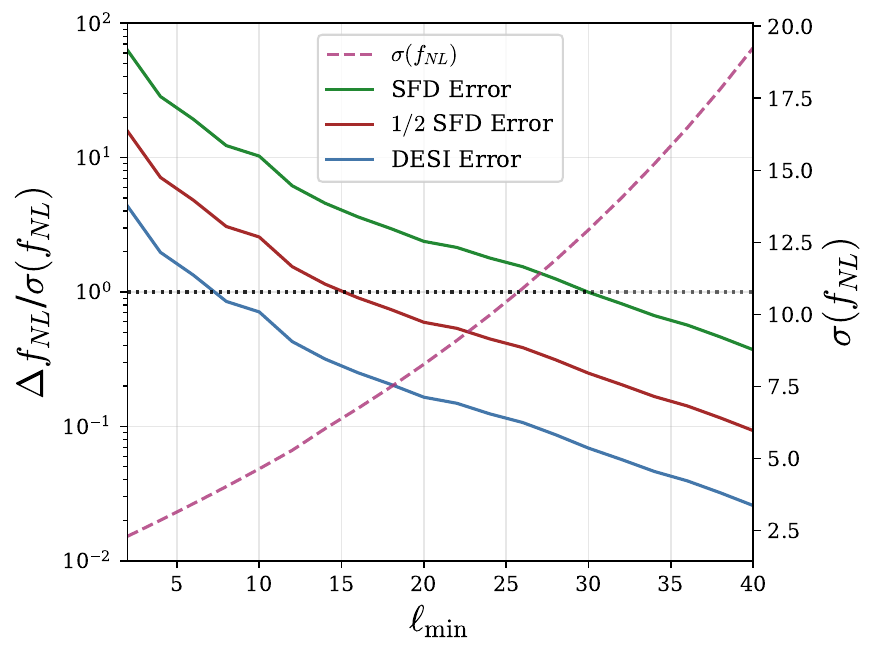}
    \caption{Uncertainty-normalized bias on \(\fnl\) as a function of the $\ell_{\rm min}$ cut for three different dust error amplitudes (colored curves). The thin dotted line indicates $\Delta \fnl = \sigma(\fnl)$, above which $\fnl$ constraints are strongly biased. The dashed curve gives the associated uncertainty on $\fnl$ for each \(\ell_{min}\).  All cases assume \(f_{sky}=0.75\).}
    \label{fig:biasvsellmin_fixedRMS}
\end{figure}

\subsection{Mitigating systematic bias}

We explore two main strategies for mitigating bias on \(\fnl\). The first is to remove the contaminated large scale modes by increasing \(\ell_{min}\). This is effective in removing bias but also significantly worsens constraints on \(\fnl\) which are also strongest at low \(\ell\). Fig.~\ref{fig:bias_ellipses} illustrates this in the $\fnl$--$\Omega_c$ plane. Dust reddening errors half the size observed in the SFD map result in a strongly biased $\fnl$ constraint when all modes are used (blue), but the bias is substantially reduced when removing modes below $\ell_{\rm min}=14$ (along with some loss in constraining power).

Fig.~\ref{fig:biasvsellmin_fixedRMS} shows how the uncertainty-normalized bias and constraining power depend on this $\ell_{\rm min}$ threshold for a few levels of calibration error (solid lines), assuming a survey with \(\fsky=0.75\).
The dotted black line indicates $\Delta\fnl/\sigma(\fnl) = 1$ above which a constraint is significantly biased, and the dashed pink curve indicates the corresponding uncertainty on $\fnl$ for a given scale cut.
For an error in the galaxy density field corresponding to using the SFD map (green curve), we find that we would need \(\ell_{min} = 30\) to achieve \(\Delta \fnl < \sigma (\fnl) \), corresponding to \(\sigma (\fnl) \approx 13\). If we instead assume that the dust map over 3/4 of the sky can be measured to the level of the current DESI dust map zero-point errors, we find that cutting at \(\ell_{min} = 7\) can provide unbiased constraints with \(\sigma (\fnl) \approx 4\). Unfortunately this is still significantly higher than the target constraining power of $\sigma(\fnl)\lesssim 1$, despite its optimistic assumptions about the knowledge of the dust map.

\begin{figure}[h!]
    \centering
    \includegraphics[width=\linewidth]{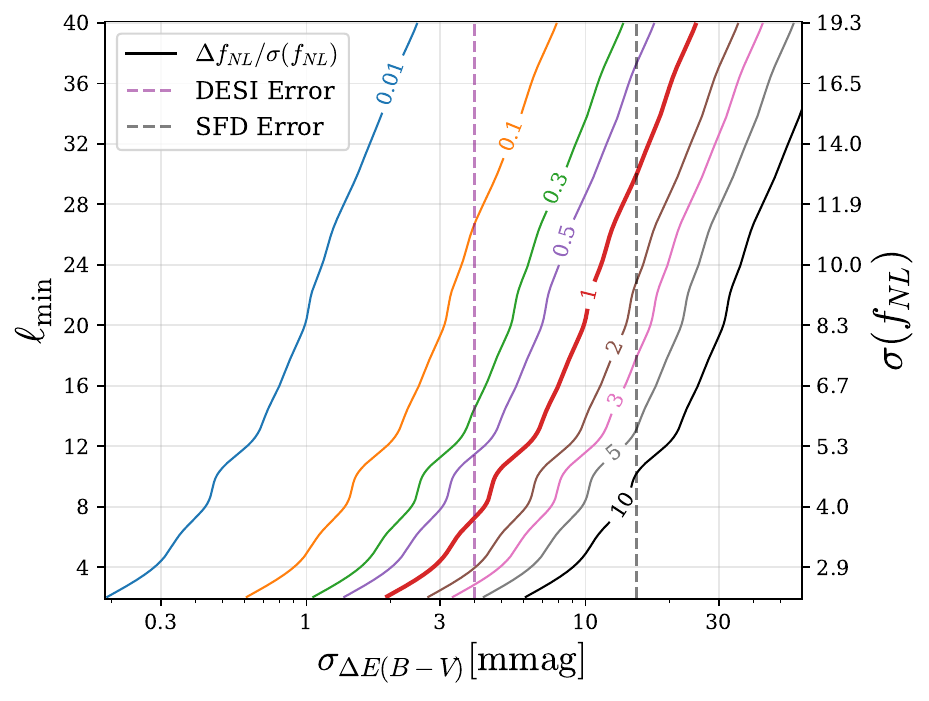}
    \caption{Contour plots of normalized bias on \(\fnl\) with changing $\ell_{\rm min}$
    and dust map errors. 
    Dashed lines indicate error amplitudes corresponding to the SFD and DESI dust maps. We use \(f_{sky}=0.75\) for all curves, though note that the DESI dust map only covers $\sim{33\%} $ of the sky.}
    \label{fig:bias_RMS_contours}
\end{figure}

Expanding to include a wider range of \(\sigmaebvdiff\) values, Fig.~\ref{fig:bias_RMS_contours} shows contours of normalized \(\fnl\) bias across varying angular scale cuts and dust map errors. Retaining nearly all angular scales while reaching \(\sigma(\fnl)\approx2\) with \(\Delta\fnl/\sigma(\fnl)\sim0.3\) requires \(\sigmaebvdiff\approx1\)~mmag. This corresponds to a \(\sim0.15\%\) rms fluctuation in the galaxy number density for the most constraining redshift bin, roughly four times smaller than the zero-point error of the DESI dust map and more than an order of magnitude smaller than the SFD--DESI difference.

Rather than simply throwing away low-$\ell$ modes, a second strategy is to exclude regions of the sky where the dust correction is poorly understood.
The benefit of this strategy in terms of absolute bias on $\fnl$ depends solely on how much the residual extinction error is reduced in the retained area since at fixed \(\ell_{\min}\) and $\sigmaebvdiff$, the bias \(\Delta\fnl\) is independent of \(\fsky\).
The statistical uncertainty, however, grows as \(\sigma(\fnl)\propto\fsky^{-1/2}\), such that 
the normalized bias scales as
\begin{equation}\label{eq:relbias_propto}
    \frac{\Delta \fnl}{\sigma(\fnl)} \propto \sqrt{\fsky} \, \bar{s}^2 \, R_\lambda^2 \, \sigmaebvdiff^2 .
\end{equation}

Masking is then quite effective for hardening $\fnl$ constraints when the masked regions carry a disproportionate share of the extinction error, as it contributes both through reducing bias as \(\sigmaebvdiff^2\) and inflating constraints as \(\fsky^{-1/2}\).

To compare these strategies on equal footing, Table~\ref{tab:bias_sigmafnl} gives a bias-limited constraint: \(\sigma(\fnl)\) at the \(\ell_{\min}\) where \(\Delta\fnl<\sigma(\fnl)\), for a grid of \(\sigmaebvdiff\) and \(\fsky\).
Starting from SFD-level errors (\(\sigmaebvdiff=15\)~mmag) at \(\fsky=0.75\), 
one can see that it is worth removing more than half the area down to $\fsky=0.33$ if it reduces the average reddening error by even a third.

The two strategies differ in which modes they remove from the analysis. A sky cut effectively removes modes across all multipoles, whereas a scale cut removes the modes below \(\ell_{\min}\). Because the \(\fnl\) signal is concentrated at the lowest multipoles, a scale cut is more costly: reducing \(\fsky\) from 0.75 to 0.33 increases \(\sigma(\fnl)\) by \(\sqrt{0.75/0.33}\approx1.5\), comparable to raising \(\ell_{\min}\) from 2 to only \(\sim\)6, despite discarding vastly more modes. 
In terms of bias, a low-$\ell$ scale cut removes the modes where the calibration errors are largest (Fig.~\ref{fig:dust_maps}), while a sky cut effectively removes modes across $\ell$ and only reduces the bias if the masked regions carry above-average calibration errors. 
Sky cuts are therefore inexpensive but effective only when accurately targeting areas where dust error is largest, whereas scale cuts are effective at hardening the analysis but costly in terms of constraining power. 

The two observed configurations illustrate this tradeoff. The DESI map on its current footprint (\(\sigmaebvdiff=4\)~mmag, \(\fsky=0.33\)) yields a bias-limited \(\sigma(\fnl)\approx4.8\), compared to \(\sigma(\fnl)\approx12.8\) for SFD over \(\fsky=0.75\) (\(\sigmaebvdiff=15\)~mmag). The more accurate map over the smaller area is thus preferable by nearly a factor of three. Both values are somewhat optimistic. The DESI value includes only zero-point errors, while the SFD value assumes an error amplitude measured within the high-latitude DESI footprint, which likely underestimates SFD errors in the additional lower-latitude sky included at \(\fsky=0.75\).

Sky and scale cuts are not the only options. If a spatial template for the reddening error is available, it can be regressed or deprojected from the galaxy overdensity map as is done in e.g. \cite{chaussidon2025constrainingprimordialnongaussianitydesi}. However, as noted in \citep{desy6galaxyclustering} (App.~A), this poses significant risk of over-correction if the template correlates with large-scale structure, as the SFD errors do through extragalactic contamination of the far-infrared emission \cite{2019ApJ...870..120C,  chiang2023correctedsfdaccurategalactic}.
Alternatively, one can marginalize over the amplitude of a template for the contaminating power spectrum \(C_\ell^{\rm cal}\). This requires no direct spatial template, but because both \(C_\ell^{\rm cal}\) and the \(\fnl\) signal are highest at low \(\ell\), it may absorb much of the \(\fnl\) constraining power, depending on the template shape. 
These approaches generalize the cuts considered above: masking is equivalent to deprojecting binary pixel-space templates, one per excluded pixel, and a scale cut is equivalent to marginalizing over a free amplitude for each \(C_\ell\) with \(\ell<\ell_{\min}\). In practice, an analysis will likely need to combine several of these techniques.

Reaching competitive \(\fnl\) constraints with SPHEREx angular clustering will therefore require better extinction calibration than current maps provide, together with some combination of the mitigation strategies above. Joint estimation of dust and LSS is another promising way to incorporate uncertainties in the reddening \cite{Bravo_2021}, and complementary dust maps \cite{lee2026tracinggalacticdustreddening} with different systematics can help place stronger priors on the size and spatial distribution of errors.   
We leave forecasting template deprojection and marginalization and the risk of over-correction using these templates to future work.

\begin{table}[h!]
\centering
\caption{Smallest unbiased constraint $\sigma(\fnl)$ for various sky fractions and extinction error amplitudes \(\sigmaebvdiff\) (in magnitudes). Constraints use the smallest \(\ell_{\min}\) for which \(\Delta \fnl < \sigma(\fnl)\).  $(\sigmaebvdiff = 0.004, \fsky=0.33)$ approximates the zero-point error and current footprint of the DESI reddening map. $(\sigmaebvdiff = 0.015, \fsky=0.75)$ approximates the current SFD reddening error.}

\begin{tabular}{c|cccc}
& \multicolumn{4}{c}{\textbf{\(\sigmaebvdiff\)}} \\ 
\textbf{$f_{\mathrm{sky}}$} & 0.002 & 0.004 & 0.01 & 0.015 \\ 
\hline
$0.33$ & 3.4 & 4.8 & 10.3 & 16.4 \\[5pt]
$0.5$  & 3.0 & 4.3 & 9.4  & 14.5 \\[5pt]
$0.75$ & 2.6 & 3.8 & 8.4  & 12.8 \\
\hline
\end{tabular}

\vspace{6pt}
\label{tab:bias_sigmafnl}
\end{table}

\FloatBarrier

\section{Conclusion}\label{sec:conclusion}
We forecast constraints on $\fnl$ from a conservative tomographic angular clustering analysis of simulated SPHEREx samples split by photometric redshift precision, using only auto power spectra and marginalizing over cosmology, galaxy bias, redshift-distribution shifts and stretches, and magnification bias. In the absence of angular systematics, most of the constraining power comes from the high-redshift, low-precision samples, owing to their large bias and volume. Constraints saturate at $\sigma(\fnl)\simeq 2.3$ with only two to three bins per subsample, leaving freedom to choose binning schemes that reduce sensitivity to systematics and modeling assumptions at little cost in precision. Our uncertainty is roughly twice that of the recent tomographic SPHEREx forecast of \citet{Lukens_2026}; this is expected as they include cross-spectra among all bins and subsamples and fix most cosmological and nuisance parameters to isolate relativistic effects, whereas we adopt a more conservative setup.

We then propagated spatially varying errors in Galactic extinction corrections into biases on $\fnl$, using the difference between the SFD and DESI reddening maps as a proxy for current extinction errors. At this level, the errors bias $\fnl$ by many times its statistical uncertainty. Even errors at the DESI zero-point level (4\,mmag) over the DESI footprint produce a $\sim3\sigma$ bias. Raising $\ell_{\min}$ removes the bias but discards the modes that carry much of the signal. Alternatively, masking can improve unbiased constraints: the bias scales quadratically with the reddening error, while $\sigma(\fnl)$ grows only as $\fsky^{-1/2}$, so masking regions with above-average extinction errors can yield a tighter unbiased constraint than a scale cut, provided such regions can be identified. With current maps, bias-limited constraints range from $\sigma(\fnl)\approx4.8$ (DESI footprint, zero-point errors only) to $\approx13$ (SFD over $\fsky=0.75$). Retaining nearly all scales requires $\sigmaebvdiff\approx1$\,mmag, corresponding to $\lesssim0.15\%$ rms galaxy density fluctuations at $\texttt{NSIDE}$ 256 in the most constraining bins.

Meeting this target will require improved extinction maps, sample selections that minimize flux sensitivity (low $s(z)$), and additional mitigation such as template deprojection or $C_\ell$-template marginalization (with attention to over-correction). Extinction is only one source of angular systematics, with stellar contamination \cite{stargalsep} and spatially varying observing conditions \cite{desy6masking, desy6galaxyclustering} requiring control to comparable precision. Achieving robust constraints with $\sigma(\fnl)\sim\mathcal{O}(1)$ with photometric clustering will therefore require careful construction of LSS catalogs with highly uniform selection much better than current reddening maps achieve, and/or the incorporation of external datasets that can provide additional constraining power.

\acknowledgements
The authors thank Richard Feder and Martin White for useful discussions.
NO was supported by the N3AS Undergraduate Research Program. NW was supported by the Chamberlain Fellowship at Lawrence Berkeley National Laboratory.

\textit{Author Contributions:}
{NO} performed the analysis. NW provided guidance and contributed minor analysis. Both authors contributed to writing the manuscript. 

The analysis made use of the software tools {\sc SciPy}~\citep{Jones:2001}, {\sc NumPy}~\citep{Oliphant:2006}, {\sc Astropy} ~\citep{astropy:2013, astropy:2018}, \healpix{} \citep{Gorski_2005}, and {\sc Matplotlib}~\citep{Hunter:2007}.

This work was supported in part by the Director, Office of Science, Office of High Energy Physics of the US Department of Energy under contract No. DE-AC025CH11231. 
This research used resources of the National Energy Research Scientific Computing Center (NERSC), a U.S. Department of Energy Office of Science User Facility operated under the same contract as above.

\appendix

\section{Estimating magnification bias ($s(z)$)}\label{sec:sz}
The relative sample response to a change in flux is a key factor determining the sensitivity of a galaxy sample to systematics in the flux measurements:
\begin{equation}
    s(z, m_{\rm lim}) = \frac{d \log_{10} N_{\rm gal}(< m_{\rm lim})}{d m_{\rm lim}}
\end{equation}
where $m_{\rm lim}$ defines faint-end cut for a magnitude-limited sample.
This is exactly the magnification bias, which is typically considered in terms of its contribution to the observed density field since it encodes how the relative number of observed galaxies changes due to foreground matter fluctuations magnifying the light from background galaxies. It also serves as a very useful parameter for characterizing the sensitivity of a given subsample of galaxies to \textit{errors} in their measured flux, such as from imperfect dereddening due to errors in the dust map \cite{magbiasnote}.

We don't have $s(z)$ estimates from the public SPHEREx simulations, but we estimate plausible values using DR9 data from the DESI Legacy Surveys (LS) \cite{2019AJ....157..168D} as described in the companion note \cite{magbiasnote}, since SPHEREx will likely use the Legacy Surveys to select their targets and perform forced photometry in the SPHEREx bands \cite{huai2026simulating}. We use cross-matched observations from Hyper Suprime-Cam (HSC) so that we can use HSC's higher quality photo-$z$'s and shape measurements, selecting all objects in the Autumn field of HSC PDR3 \cite{Aihara_2022} with RA $>$ 15 that were also detected in DR9 and have $17 < Z_{AB} < 22.2$ (we use extinction-corrected DR9 magnitudes), as well as \texttt{MASKBITS}$=0$ to exclude objects in regions flagged for imaging artifacts. 
The magnitude selection is based on the fiducial SPHEREx selection described in \cite{huai2026simulating}.

High redshift galaxies that carry much of the $\fnl$ signal will likely contain many QSOs and these would have a high likelihood of being removed by a solely-morphological star-galaxy classifier.  We therefore use a mixed color and morphological classifier by first constructing a high-confidence star training sample that is bright, point-like, and near the stellar locus in $(r-z, z-W1)$ color-space:
\begin{align}
    17 < z_{\rm AB} < 20\\
    \texttt{TYPE=PSF}\, ({\rm LS})\\
    \texttt{{i\_extendedness\_value}}=0 \, ({\rm HSC})\\
    z - W1 < 0.5\,(r - z) + 0.5
\end{align} 
We then fit a cubic spline to the stellar locus in $(g-r, r-z, z-W1)$ color space and we remove objects from the \textit{full} sample that are both point-like in DR9 and close to the stellar locus, defined as having a closest-distance to the spline that is below the 95\%-ile of such distances for the high-confidence star sample. This removes 2.5\% of our objects as confident stars, to leave us with a fiducial galaxy sample that has good photometry, few stars, and $17 < Z_{AB} < 22.2$.

Using HSC PDR3 photo-$z$'s ($\texttt{dnnz\_photoz\_best}$), we exclude galaxies with $z_{\rm phot} < 0.1$ and group the remainder into rolling redshift bins of width $\Delta z = 0.4$ (centered at $z_c \in \{0.2, 0.4, \ldots, 3.2\}$). We then estimate the slope $s(z_c, Z_{AB}^{\rm max})$ for each redshift interval via OLS linear regression: 
\begin{equation}
    \log_{10} N_{\rm gal}(<Z_{AB}^{\rm max}, z_c) = s(z_c) \cdot Z_{AB}^{\rm max} + C_0
\end{equation} over $\sim 15$ points within a 0.4-mag window centered on $Z_{AB}^{\rm max}$.

While the estimated $s(z)$ balloons for $z\gtrsim2.6$, the number of galaxies at these redshifts drops precipitously to only a few thousand. These bins contribute significantly to $\fnl$ (Fig.~\ref{fig:unmarg_uncerts}) so to avoid hinging the bias estimates in Sec.~\ref{sec:systematics} on these less precise high-$z$  measurements, we assume a fixed $s(z)=0.49$ for $z\ge2.6$. 
\begin{figure}[h!]
    \centering
    \includegraphics[width=\linewidth]{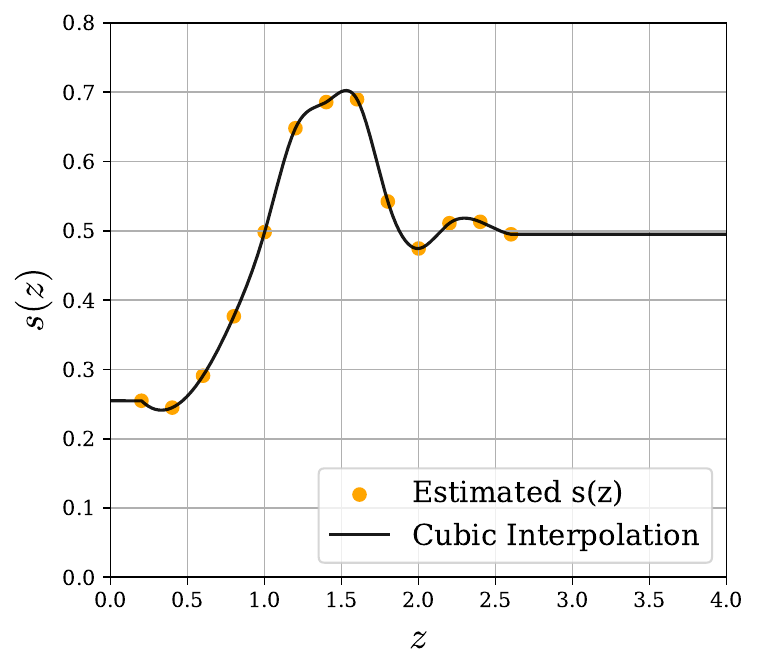}
    \caption{Magnification bias used for all SPHEREx subsamples. We assume a cubic spline interpolation of $s(z)$ values measured from Legacy Survey galaxies following a SPHEREx-like selection.}
    \label{fig:sz}
\end{figure}
Fig.~\ref{fig:sz} shows the $s(z)$ we assume for all of our SPHEREx subsamples.

Note that these $s(z)$ measurements are approximate and depend sensitively on the specific galaxy selection. Real SPHEREx samples will use different photo-$z$ estimators and binning (e.g. \cite{Feder:2023rqg, Feder:2026anf}), as well as additional cuts beyond a single limiting magnitude.

\newpage
\bibliographystyle{apsrev4-2}
\bibliography{ref.bib}

@article{SPHEREx_main,
  title={Cosmology with the SPHEREX all-sky spectral survey},
  author={Dor{\'e}, Olivier and Bock, Jamie and Ashby, Matthew and Capak, Peter and Cooray, Asantha and de Putter, Roland and Eifler, Tim and Flagey, Nicolas and Gong, Yan and Habib, Salman and others},
  journal={arXiv preprint arXiv:1412.4872},
  year={2014}
}

@misc{baumann2012tasilecturesinflation,
      title={TASI Lectures on Inflation}, 
      author={Daniel Baumann},
      year={2012},
      eprint={0907.5424},
      archivePrefix={arXiv},
      primaryClass={hep-th},
      url={https://arxiv.org/abs/0907.5424}, 
}

@article{meerburg2019primordial,
  title={Primordial non-gaussianity},
  author={Meerburg, P Daniel and Green, Daniel and Abidi, Muntazir and Amin, Mustafa A and Adshead, Peter and Ahmed, Zeeshan and Alonso, David and Ansarinejad, Behzad and Armstrong, Robert and Avila, Santiago and others},
  journal={arXiv preprint arXiv:1903.04409},
  year={2019}
}

@article{planckPNG,
  title={Planck 2018 results-IX. Constraints on primordial non-Gaussianity},
  author={Akrami, Yashar and Arroja, F and Ashdown, Mark and Aumont, J and Baccigalupi, C and Ballardini, M and Banday, AJ and Barreiro, RB and Bartolo, N and Basak, S and others},
  journal={Astronomy \& Astrophysics},
  volume={641},
  pages={A9},
  year={2020},
  publisher={EDP sciences}
}

@article{scale_dependent_bias,
  title={Primordial non-Gaussianity, scale-dependent bias, and the bispectrum of galaxies},
  author={Jeong, Donghui and Komatsu, Eiichiro},
  journal={The Astrophysical Journal},
  volume={703},
  number={2},
  pages={1230},
  year={2009},
  publisher={IOP Publishing}
}

@article{PNG_DESI,
  title={Local primordial non-Gaussianity from the large-scale clustering of photometric DESI luminous red galaxies},
  author={Rezaie, Mehdi and Ross, Ashley J and Seo, Hee-Jong and Kong, Hui and Porredon, Anna and Samushia, Lado and Chaussidon, Edmond and Krolewski, Alex and de Mattia, Arnaud and Beutler, Florian and others},
  journal={Monthly Notices of the Royal Astronomical Society},
  pages={stae886},
  year={2024},
  publisher={Oxford University Press}
}

@article{CCL_paper,
  title={Core cosmology library: Precision cosmological predictions for LSST},
  author={Chisari, Nora Elisa and Alonso, David and Krause, Elisabeth and Leonard, C Danielle and Bull, Philip and Neveu, J{\'e}r{\'e}my and Villarreal, Antonio and Singh, Sukhdeep and McClintock, Thomas and Ellison, John and others},
  journal={The Astrophysical Journal Supplement Series},
  volume={242},
  number={1},
  pages={2},
  year={2019},
  publisher={IOP Publishing}
}

@misc{SPHx_github,
    howpublished={\url{https://github.com/SPHEREx/Public-products}}
}

@article{weaverdyck2021mitigating,
  title={Mitigating contamination in LSS surveys: a comparison of methods},
  author={Weaverdyck, Noah and Huterer, Dragan},
  journal={Monthly Notices of the Royal Astronomical Society},
  volume={503},
  number={4},
  pages={5061--5084},
  year={2021},
  publisher={Oxford University Press}
}

@book{HutererTextbook,
    author = "Huterer, Dragan",
    title = "{A Course in Cosmology}",
    doi = "10.1017/9781009070232",
    isbn = "978-1-009-07023-2",
    publisher = "Cambridge University Press",
    month = "3",
    year = "2023"
}

@article{porredon2022dark,
  title={Dark Energy Survey Year 3 results: Cosmological constraints from galaxy clustering and galaxy-galaxy lensing using the MagLim lens sample},
  author={Porredon, Anna and Crocce, M and Elvin-Poole, J and Cawthon, R and Giannini, G and De Vicente, J and Carnero Rosell, A and Ferrero, Ismael and Krause, E and Fang, X and others},
  journal={Physical Review D},
  volume={106},
  number={10},
  pages={103530},
  year={2022},
  publisher={APS}
}

@article{fang2020beyond,
  title={Beyond Limber: Efficient computation of angular power spectra for galaxy clustering and weak lensing},
  author={Fang, Xiao and Krause, Elisabeth and Eifler, Tim and MacCrann, Niall},
  journal={Journal of Cosmology and Astroparticle Physics},
  volume={2020},
  number={05},
  pages={010},
  year={2020},
  publisher={IOP Publishing}
}

@article{kaiser1987clustering,
  title={Clustering in real space and in redshift space},
  author={Kaiser, Nick},
  journal={Monthly Notices of the Royal Astronomical Society},
  volume={227},
  number={1},
  pages={1--21},
  year={1987},
  publisher={The Royal Astronomical Society}
}

@article{hamilton1998linear,
  title={Linear redshift distortions: A Review},
  author={Hamilton, AJS},
  journal={The Evolving Universe: Selected Topics on Large-Scale Structure and on the Properties of Galaxies},
  pages={185--275},
  year={1998},
  publisher={Springer}
}

@article{bartelmann2001weak,
  title={Weak gravitational lensing},
  author={Bartelmann, Matthias and Schneider, Peter},
  journal={Physics Reports},
  volume={340},
  number={4-5},
  pages={291--472},
  year={2001},
  publisher={Elsevier}
}

@article{mag_param_prior,
  title={Magnification bias estimators for realistic surveys: an application to the BOSS survey},
  author={Wenzl, Lukas and Chen, Shi-Fan and Bean, Rachel},
  journal={Monthly Notices of the Royal Astronomical Society},
  volume={527},
  number={2},
  pages={1760--1773},
  year={2024},
  publisher={Oxford University Press}
}

@article{de2017next,
  title={Next non-Gaussianity frontier: What can a measurement with $\sigma (f_{NL})\leq 1$ tell us about multifield inflation?},
  author={de Putter, Roland and Gleyzes, J{\'e}r{\^o}me and Dor{\'e}, Olivier},
  journal={Physical Review D},
  volume={95},
  number={12},
  pages={123507},
  year={2017},
  publisher={APS}
}

@article{bellomo2020beware,
  title={Beware of commonly used approximations. Part I. Errors in forecasts},
  author={Bellomo, Nicola and Bernal, Jos{\'e} Luis and Scelfo, Giulio and Raccanelli, Alvise and Verde, Licia},
  journal={Journal of Cosmology and Astroparticle Physics},
  volume={2020},
  number={10},
  pages={016},
  year={2020},
  publisher={IOP Publishing}
}

@article{albrecht2009findings,
  title={Findings of the joint dark energy mission figure of merit science working group},
  author={Albrecht, Andreas and Amendola, Luca and Bernstein, Gary and Clowe, Douglas and Eisenstein, Daniel and Guzzo, Luigi and Hirata, Christopher and Huterer, Dragan and Kirshner, Robert and Kolb, Edward and others},
  journal={arXiv preprint arXiv:0901.0721},
  year={2009}
}

@article{coe2009fisher,
  title={Fisher matrices and confidence ellipses: a quick-start guide and software},
  author={Coe, Dan},
  journal={arXiv preprint arXiv:0906.4123},
  year={2009}
}

@article{FKEM_nonlimber,
  title={The N5K Challenge: Non-Limber Integration for LSST Cosmology},
  author={Leonard, C Danielle and Ferreira, Tassia and Fang, Xiao and Reischke, Robert and Schoeneberg, Nils and Tr{\"o}ster, Tilman and Alonso, David and Campagne, Jean-Eric and Lanusse, Fran{\c{c}}ois and Slosar, An{\v{z}}e and others},
  journal={arXiv preprint arXiv:2212.04291},
  year={2022}
}

@article{DESI_dustmap,
  title={Stellar reddening map from DESI imaging and spectroscopy},
  author={Zhou, Rongpu and Guy, Julien and Koposov, Sergey E and Schlafly, Edward F and Schlegel, David and Aguilar, Jessica and Ahlen, Steven and Bailey, Stephen and Bianchi, David and Brooks, David and others},
  journal={arXiv preprint arXiv:2409.05140},
  year={2024}
}

@article{SFD98_paper,
  title={Maps of dust infrared emission for use in estimation of reddening and cosmic microwave background radiation foregrounds},
  author={Schlegel, David J and Finkbeiner, Douglas P and Davis, Marc},
  journal={The Astrophysical Journal},
  volume={500},
  number={2},
  pages={525},
  year={1998},
  publisher={IOP Publishing}
}

@article{huterer2013calibration,
  title={Calibration errors unleashed: effects on cosmological parameters and requirements for large-scale structure surveys},
  author={Huterer, Dragan and Cunha, Carlos E and Fang, Wenjuan},
  journal={Monthly Notices of the Royal Astronomical Society},
  volume={432},
  number={4},
  pages={2945--2961},
  year={2013},
  publisher={The Royal Astronomical Society}
}

@article{Planck:2018jri,
    author = "Akrami, Y. and others",
    collaboration = "Planck",
    title = "{Planck 2018 results. X. Constraints on inflation}",
    eprint = "1807.06211",
    archivePrefix = "arXiv",
    primaryClass = "astro-ph.CO",
    doi = "10.1051/0004-6361/201833887",
    journal = "Astron. Astrophys.",
    volume = "641",
    pages = "A10",
    year = "2020"
}

@article{Dalal:2007cu,
    author = "Dalal, Neal and Dore, Olivier and Huterer, Dragan and Shirokov, Alexander",
    title = "{The imprints of primordial non-gaussianities on large-scale structure: scale dependent bias and abundance of virialized objects}",
    eprint = "0710.4560",
    archivePrefix = "arXiv",
    primaryClass = "astro-ph",
    doi = "10.1103/PhysRevD.77.123514",
    journal = "Phys. Rev. D",
    volume = "77",
    pages = "123514",
    year = "2008"
}

@article{Slosar:2008hx,
    author = "Slosar, Anze and Hirata, Christopher and Seljak, Uros and Ho, Shirley and Padmanabhan, Nikhil",
    title = "{Constraints on local primordial non-Gaussianity from large scale structure}",
    eprint = "0805.3580",
    archivePrefix = "arXiv",
    primaryClass = "astro-ph",
    doi = "10.1088/1475-7516/2008/08/031",
    journal = "JCAP",
    volume = "08",
    pages = "031",
    year = "2008"
}

@article{Lazeyras:2022koc,
    author = "Lazeyras, Titouan and Barreira, Alexandre and Schmidt, Fabian and Desjacques, Vincent",
    title = "{Assembly bias in the local PNG halo bias and its implication for f $_{NL}$ constraints}",
    eprint = "2209.07251",
    archivePrefix = "arXiv",
    primaryClass = "astro-ph.CO",
    doi = "10.1088/1475-7516/2023/01/023",
    journal = "JCAP",
    volume = "01",
    pages = "023",
    year = "2023"
}

@article{Sullivan:2023qjr,
    author = "Sullivan, James M. and Prijon, Tijan and Seljak, Uros",
    title = "{Learning to concentrate: multi-tracer forecasts on local primordial non-Gaussianity with machine-learned~bias}",
    eprint = "2303.08901",
    archivePrefix = "arXiv",
    primaryClass = "astro-ph.CO",
    doi = "10.1088/1475-7516/2023/08/004",
    journal = "JCAP",
    volume = "08",
    pages = "004",
    year = "2023"
}

@article{Barreira:2020ekm,
    author = "Barreira, Alexandre",
    title = "{On the impact of galaxy bias uncertainties on primordial non-Gaussianity constraints}",
    eprint = "2009.06622",
    archivePrefix = "arXiv",
    primaryClass = "astro-ph.CO",
    doi = "10.1088/1475-7516/2020/12/031",
    journal = "JCAP",
    volume = "12",
    pages = "031",
    year = "2020"
}

@misc{desy6masking,
    author = "Rodr{\'\i}guez-Monroy, M. and others",
    collaboration = "DES",
    title = "{Dark Energy Survey Year 6 Results: improved mitigation of spatially varying observational systematics with masking}",
    eprint = "2509.07943",
    archivePrefix = "arXiv",
    primaryClass = "astro-ph.CO",
    reportNumber = "DES-2024-0878, FERMILAB-PUB-25-0630-PPD",
    month = "9",
    year = "2025"
}

@misc{desy6galaxyclustering,
    author = "Weaverdyck, N. and others",
    collaboration = "DES",
    title = "{Dark Energy Survey Year 6 Results: MagLim++ Lens Sample Selection and Measurements of Galaxy Clustering}",
    eprint = "2601.14484",
    archivePrefix = "arXiv",
    primaryClass = "astro-ph.CO",
    reportNumber = "FERMILAB-PUB-26-0030-PPD",
    month = "1",
    year = "2026"
}

@misc{stargalsep,
    author = "Weaverdyck, Noah and Schlegel, David and Raichoor, Anand and Sevilla-Noarbe, Ignacio",
    title = "{Taming Additive Systematics via Redshift-Bin-Optimized Star-Galaxy Separation}",
    eprint = "2605.04220",
    archivePrefix = "arXiv",
    primaryClass = "astro-ph.CO",
    month = "5",
    year = "2026"
}

@article{Gorski_2005,
   title={HEALPix: A Framework for High‐Resolution Discretization and Fast Analysis of Data Distributed on the Sphere},
   volume={622},
   ISSN={1538-4357},
   url={http://dx.doi.org/10.1086/427976},
   DOI={10.1086/427976},
   number={2},
   journal={\apj},
   publisher={American Astronomical Society},
   author={Gorski, K. M. and others},
   year={2005},
   month=apr, pages={759–771} }

@article{astropy:2013,
    author = "Robitaille, Thomas P. and others",
    collaboration = "Astropy",
    title = "{Astropy: A Community Python Package for Astronomy}",
    eprint = "1307.6212",
    archivePrefix = "arXiv",
    primaryClass = "astro-ph.IM",
    doi = "10.1051/0004-6361/201322068",
    journal = "Astron. Astrophys.",
    volume = "558",
    pages = "A33",
    year = "2013"
}

@article{astropy:2018,
    author = "Price-Whelan, A. M. and others",
    title = "{The Astropy Project: Building an Open-science Project and Status of the v2.0 Core Package}",
    eprint = "1801.02634",
    archivePrefix = "arXiv",
    doi = "10.3847/1538-3881/aabc4f",
    journal = "Astron. J.",
    volume = "156",
    number = "3",
    pages = "123",
    year = "2018"
}

@Misc{Jones:2001,
  author =    {Jones, Eric and Oliphant, Travis and Peterson, Pearu  and others},
  title =     {{SciPy}: Open source scientific tools for {Python}},
  year =      {2001},
  note = {[Online; accessed 2019]},
  url = "http://www.scipy.org/"
}

@book{Oliphant:2006,
  author    = {Oliphant, Travis E.}, 
  title     = {A guide to NumPy},
  publisher = {Trelgol Publishing},
  year      = 2006,
  address   = {USA},
}

@article{Hunter:2007,
	author         = "Hunter, John D.",
	title          = "{Matplotlib: A 2D Graphics Environment}",
	journal        = "Computing in Science \& Engineering",
	volume         = "9",
	year           = "2007",
	pages          = "90-95",
	doi            = "10.1109/MCSE.2007.55",
}

@article{Wen_2025,
   title={Separating angular and radial modes with spherical-Fourier Bessel power spectrum on all scales and implications for systematics mitigation},
   volume={112},
   ISSN={2470-0029},
   url={http://dx.doi.org/10.1103/hqc3-tbxc},
   DOI={10.1103/hqc3-tbxc},
   number={6},
   journal={Physical Review D},
   publisher={American Physical Society (APS)},
   author={Wen, Robin Y. and Gebhardt, Henry S. Grasshorn and Heinrich, Chen and Doré, Olivier},
   year={2025},
   month=Sept }

@misc{bruton2026demonstratingusesphericalfourier,
      title={Demonstrating the Use of the Spherical Fourier Bessel Basis for Large Scale Clustering Systematics Discovery and Mitigation with eBOSS}, 
      author={Sean Bruton and James R. Cheshire IV and Olivier Doré and Henry S. Grasshorn Gebhardt and Robin Y. Wen},
      year={2026},
      eprint={2605.10935},
      archivePrefix={arXiv},
      primaryClass={astro-ph.CO},
      url={https://arxiv.org/abs/2605.10935}, 
}

@article{Grasshorn_Gebhardt_2021,
   title={Fabulous code for spherical Fourier-Bessel decomposition},
   volume={104},
   ISSN={2470-0029},
   url={http://dx.doi.org/10.1103/PhysRevD.104.123548},
   DOI={10.1103/physrevd.104.123548},
   number={12},
   journal={Physical Review D},
   publisher={American Physical Society (APS)},
   author={Grasshorn Gebhardt, Henry S. and Doré, Olivier},
   year={2021},
   month=Dec }

@article{Feder:2023rqg,
    author = "Feder, Richard M. and Masters, Daniel C. and Lee, Bomee and Bock, James J. and Chiang, Yi-Kuan and Choi, Ami and Dore, Olivier and Hemmati, Shoubaneh and Ilbert, Olivier",
    title = "{The Universe SPHEREx Will See: Empirically Based Galaxy Simulations and Redshift Predictions}",
    eprint = "2312.04636",
    archivePrefix = "arXiv",
    primaryClass = "astro-ph.CO",
    doi = "10.3847/1538-4357/ad596d",
    journal = "Astrophys. J.",
    volume = "972",
    number = "1",
    pages = "68",
    year = "2024"
}

@misc{Feder:2026anf,
    author = "Feder, Richard M. and Parker, Liam and Seljak, Uro{\v{s}}",
    title = "{A Probabilistic Autoencoder for Galaxy SED Reconstruction and Redshift Estimation: Application to Mock SPHEREx Spectrophotometry}",
    eprint = "2603.24668",
    archivePrefix = "arXiv",
    primaryClass = "astro-ph.IM",
    month = "3",
    year = "2026"
}

@article{DES:2026lhi,
    author = "Legnani, E. and others",
    collaboration = "DES",
    title = "{Dark Energy Survey year 6 results: Magnification modeling and its impact on galaxy clustering and galaxy-galaxy lensing cosmology}",
    eprint = "2601.14833",
    archivePrefix = "arXiv",
    primaryClass = "astro-ph.CO",
    reportNumber = "DES-2025-0949, FERMILAB-PUB-25-1006-PPD",
    doi = "10.1103/rpdb-7zyn",
    journal = "Phys. Rev. D",
    volume = "113",
    number = "12",
    pages = "123520",
    year = "2026"
}

@article{huai2026simulating,
  title={Simulating Spectral Confusion in SPHEREx Photometry and Redshifts},
  author={Huai, Zhaoyu and Bock, James J and Cheng, Yun-Ting and De Janvry, Jean Choppin and Bruton, Sean and Cheshire IV, James R and Crill, Brendan P and Dor{\'e}, Olivier and Everett, Spencer W and Faisst, Andreas L and others},
  journal={The Astrophysical Journal},
  volume={1000},
  number={1},
  pages={56},
  year={2026},
  publisher={The American Astronomical Society}
}

@article{Lukens_2026,
   title={PowerFull: fast and accurate computation of the relativistic angular galaxy power spectrum including local primordial non-Gaussianity},
   volume={2026},
   ISSN={1475-7516},
   url={http://dx.doi.org/10.1088/1475-7516/2026/11/051},
   DOI={10.1088/1475-7516/2026/11/051},
   number={11},
   journal={Journal of Cosmology and Astroparticle Physics},
   publisher={IOP Publishing},
   author={Lukens, Gregory and Jeong, Donghui},
   year={2026},
   month=Nov, pages={051} }

@ARTICLE{2019AJ....157..168D,
       author = {{Dey}, Arjun and {Schlegel}, David J. and {Lang}, Dustin and {Blum}, Robert and {Burleigh}, Kaylan and {Fan}, Xiaohui and {Findlay}, Joseph R. and {Finkbeiner}, Doug and {Herrera}, David and {Juneau}, St{\'e}phanie and et al.},
        title = "{Overview of the DESI Legacy Imaging Surveys}",
      journal = {\aj},
         year = 2019,
        month = may,
       volume = {157},
       number = {5},
          eid = {168},
        pages = {168},
          doi = {10.3847/1538-3881/ab089d},
archivePrefix = {arXiv},
       eprint = {1804.08657},
 primaryClass = {astro-ph.IM},
       adsurl = {https://scixplorer.org/abs/2019AJ....157..168D}
}

@article{Aihara_2022,
   title={Third data release of the Hyper Suprime-Cam Subaru Strategic Program},
   volume={74},
   ISSN={2053-051X},
   url={http://dx.doi.org/10.1093/pasj/psab122},
   DOI={10.1093/pasj/psab122},
   number={2},
   journal={Publications of the Astronomical Society of Japan},
   publisher={Oxford University Press (OUP)},
   author={Aihara, Hiroaki and AlSayyad, Yusra and Ando, Makoto and Armstrong, Robert and Bosch, James and Egami, Eiichi and Furusawa, Hisanori and Furusawa, Junko and Harasawa, Sumiko and Harikane, Yuichi and Hsieh, Bau-Ching and Ikeda, Hiroyuki and Ito, Kei and Iwata, Ikuru and Kodama, Tadayuki and Koike, Michitaro and Kokubo, Mitsuru and Komiyama, Yutaka and Li, Xiangchong and Liang, Yongming and Lin, Yen-Ting and Lupton, Robert H and Lust, Nate B and MacArthur, Lauren A and Mawatari, Ken and Mineo, Sogo and Miyatake, Hironao and Miyazaki, Satoshi and More, Surhud and Morishima, Takahiro and Murayama, Hitoshi and Nakajima, Kimihiko and Nakata, Fumiaki and Nishizawa, Atsushi J and Oguri, Masamune and Okabe, Nobuhiro and Okura, Yuki and Ono, Yoshiaki and Osato, Ken and Ouchi, Masami and Pan, Yen-Chen and Plazas Malagón, Andrés A and Price, Paul A and Reed, Sophie L and Rykoff, Eli S and Shibuya, Takatoshi and Simunovic, Mirko and Strauss, Michael A and Sugimori, Kanako and Suto, Yasushi and Suzuki, Nao and Takada, Masahiro and Takagi, Yuhei and Takata, Tadafumi and Takita, Satoshi and Tanaka, Masayuki and Tang, Shenli and Taranu, Dan S and Terai, Tsuyoshi and Toba, Yoshiki and Turner, Edwin L and Uchiyama, Hisakazu and Vijarnwannaluk, Bovornpratch and Waters, Christopher Z and Yamada, Yoshihiko and Yamamoto, Naoaki and Yamashita, Takuji},
   year={2022},
   month=Feb, pages={247–272} }

@misc{chaussidon2025constrainingprimordialnongaussianitydesi,
      title={Constraining primordial non-Gaussianity with DESI 2024 LRG and QSO samples}, 
      author={E. Chaussidon and C. Yèche and A. de Mattia and C. Payerne and P. McDonald and A. J. Ross and S. Ahlen and D. Bianchi and D. Brooks and E. Burtin and T. Claybaugh and A. de la Macorra and P. Doel and S. Ferraro and A. Font-Ribera and J. E. Forero-Romero and E. Gaztañaga and H. Gil-Marín and S. Gontcho A Gontcho and G. Gutierrez and J. Guy and K. Honscheid and C. Howlett and D. Huterer and R. Kehoe and D. Kirkby and T. Kisner and A. Kremin and L. Le Guillou and M. E. Levi and M. Manera and A. Meisner and R. Miquel and J. Moustakas and J. A. Newman and G. Niz and N. Palanque-Delabrouille and W. J. Percival and F. Prada and I. Pérez-Ràfols and C. Ravoux and G. Rossi and E. Sanchez and D. Schlegel and M. Schubnell and H. Seo and D. Sprayberry and G. Tarlé and M. Vargas-Magaña and B. A. Weaver and C. Zhao and H. Zou},
      year={2025},
      eprint={2411.17623},
      archivePrefix={arXiv},
      primaryClass={astro-ph.CO},
      url={https://arxiv.org/abs/2411.17623}, 
}

@ARTICLE{2019ApJ...870..120C,
       author = {{Chiang}, Yi-Kuan and {M{\'e}nard}, Brice},
        title = "{Extragalactic Imprints in Galactic Dust Maps}",
      journal = {\apj},
         year = 2019,
        month = jan,
       volume = {870},
       number = {2},
          eid = {120},
        pages = {120},
          doi = {10.3847/1538-4357/aaf4f6},
archivePrefix = {arXiv},
       eprint = {1808.03294},
 primaryClass = {astro-ph.GA},
       adsurl = {https://scixplorer.org/abs/2019ApJ...870..120C}
}

@misc{chiang2023correctedsfdaccurategalactic,
      title={Corrected SFD: A More Accurate Galactic Dust Map with Minimal Extragalactic Contamination}, 
      author={Yi-Kuan Chiang},
      year={2023},
      eprint={2306.03926},
      archivePrefix={arXiv},
      primaryClass={astro-ph.GA},
      url={https://arxiv.org/abs/2306.03926}, 
}

@unpublished{magbiasnote,
    author = {Weaverdyck, Noah},
    title  = {{On using galaxy samples' magnification bias as a measure of their susceptibility to flux errors,\\ with application to SPHEREx target selection}},
    note   = {in preparation for Res. Notes AAS},
    year   = {2026}
}

@article{Adame_2025,
   title={DESI 2024 II: sample definitions, characteristics, and two-point clustering statistics},
   volume={2025},
   ISSN={1475-7516},
   url={http://dx.doi.org/10.1088/1475-7516/2025/07/017},
   DOI={10.1088/1475-7516/2025/07/017},
   number={07},
   journal={Journal of Cosmology and Astroparticle Physics},
   publisher={IOP Publishing},
   author={Adame, A.G. and Aguilar, J. and Ahlen, S. and Alam, S. and Alexander, D.M. and Alvarez, M. and Alves, O. and Anand, A. and Andrade, U. and Armengaud, E. and Avila, S. and Aviles, A. and Awan, H. and Bailey, S. and Baltay, C. and Bault, A. and Behera, J. and BenZvi, S. and Beutler, F. and Bianchi, D. and Blake, C. and Blum, R. and Brieden, S. and Brodzeller, A. and Brooks, D. and Brown, Z. and Buckley-Geer, E. and Burtin, E. and Calderon, R. and Canning, R. and Carnero Rosell, A. and Cereskaite, R. and Cervantes-Cota, J.L. and Chabanier, S. and Chaussidon, E. and Chaves-Montero, J. and Chen, S. and Chen, X. and Claybaugh, T. and Cole, S. and Cuceu, A. and Davis, T.M. and Dawson, K. and de la Macorra, A. and de Mattia, A. and Deiosso, N. and Demina, R. and Dey, A. and Dey, B. and Ding, Z. and Doel, P. and Edelstein, J. and Eftekharzadeh, S. and Eisenstein, D.J. and Elliott, A. and Fagrelius, P. and Fanning, K. and Ferraro, S. and Ereza, J. and Findlay, N. and Flaugher, B. and Font-Ribera, A. and Forero-Sánchez, D. and Forero-Romero, J.E. and Frenk, C.S. and Garcia-Quintero, C. and Gaztañaga, E. and Gil-Marín, H. and Gontcho, S.Gontcho A. and Gonzalez-Morales, A.X. and Gonzalez-Perez, V. and Gordon, C. and Green, D. and Gruen, D. and Gsponer, R. and Gutierrez, G. and Guy, J. and Hadzhiyska, B. and Hahn, C. and Hanif, M.M.S. and Herrera-Alcantar, H.K. and Honscheid, K. and Hou, J. and Howlett, C. and Huterer, D. and Iršič, V. and Ishak, M. and Juneau, S. and Karaçaylı, N.G. and Kehoe, R. and Kent, S. and Kirkby, D. and Kitaura, F.-S. and Kong, H. and Kremin, A. and Krolewski, A. and Lai, Y. and Lan, T.-W. and Landriau, M. and Lang, D. and Lasker, J. and Le Goff, J.M. and Le Guillou, L. and Leauthaud, A. and Levi, M.E. and Li, T.S. and Lodha, K. and Magneville, C. and Manera, M. and Margala, D. and Martini, P. and Maus, M. and McDonald, P. and Medina-Varela, L. and Meisner, A. and Mena-Fernández, J. and Miquel, R. and Moon, J. and Moore, S. and Moustakas, J. and Mudur, N. and Mueller, E. and Muñoz-Gutiérrez, A. and Myers, A.D. and Nadathur, S. and Napolitano, L. and Neveux, R. and Newman, J.A. and Nguyen, N.M. and Nie, J. and Niz, G. and Noriega, H.E. and Padmanabhan, N. and Paillas, E. and Palanque-Delabrouille, N. and Pan, J. and Penmetsa, S. and Percival, W.J. and Pieri, M.M. and Pinon, M. and Poppett, C. and Porredon, A. and Prada, F. and Pérez-Fernández, A. and Pérez-Ràfols, I. and Rabinowitz, D. and Raichoor, A. and Ramírez-Pérez, C. and Ramirez-Solano, S. and Rashkovetskyi, M. and Ravoux, C. and Rezaie, M. and Rich, J. and Rocher, A. and Rockosi, C. and Roe, N.A. and Rosado-Marin, A. and Ross, A.J. and Rossi, G. and Ruggeri, R. and Ruhlmann-Kleider, V. and Samushia, L. and Sanchez, E. and Saulder, C. and Schlafly, E.F. and Schlegel, D. and Scholte, D. and Schubnell, M. and Seo, H. and Sharples, R. and Silber, J. and Slosar, A. and Smith, A. and Sprayberry, D. and Tan, T. and Tarlé, G. and Trusov, S. and Vaisakh, R. and Valcin, D. and Valdes, F. and Vargas-Magaña, M. and Verde, L. and Walther, M. and Wang, B. and Wang, M.S. and Weaver, B.A. and Weaverdyck, N. and Wechsler, R.H. and Weinberg, D.H. and White, M. and Wilson, M.J. and Yu, J. and Yu, Y. and Yuan, S. and Yèche, C. and Zaborowski, E.A. and Zarrouk, P. and Zhang, H. and Zhao, C. and Zhao, R. and Zhou, R. and Zou, H. and },
   year={2025},
   month=July, pages={017} }

@article{Bravo_2021,
   title={Simultaneous Estimation of Large-scale Structure and Milky Way Dust Extinction from Galaxy Surveys},
   volume={921},
   ISSN={1538-4357},
   url={http://dx.doi.org/10.3847/1538-4357/ac1fea},
   DOI={10.3847/1538-4357/ac1fea},
   number={2},
   journal={The Astrophysical Journal},
   publisher={American Astronomical Society},
   author={Bravo, Matías and Gawiser, Eric and Padilla, Nelson D. and DeRose, Joseph and Wechsler, Risa H. and },
   year={2021},
   month=Nov, pages={108} }

@article{Mudur_2023,
   title={Stellar-reddening-based Extinction Maps for Cosmological Applications},
   volume={949},
   ISSN={1538-4357},
   url={http://dx.doi.org/10.3847/1538-4357/acc32c},
   DOI={10.3847/1538-4357/acc32c},
   number={2},
   journal={The Astrophysical Journal},
   publisher={American Astronomical Society},
   author={Mudur, Nayantara and Park, Core Francisco and Finkbeiner, Douglas P.},
   year={2023},
   month=May, pages={47} }

@misc{lee2026tracinggalacticdustreddening,
      title={Tracing Galactic Dust Reddening with Polycyclic Aromatic Hydrocarbon Emission: SPHEREx Observations of the North Ecliptic Pole}, 
      author={Dennis Lee and Brandon Hensley and Tzu-Ching Chang and Olivier Doré and Matt Ashby and Jamie Bock and Shuang-Shuang Chen and Yun-Ting Cheng and Yi-Kuan Chiang and Asantha Cooray and Brendan Crill and Ari Cukierman and Andreas Faisst and Joe Hora and Zhaoyu and Huai and Howard Hui and Woong-Seob Jeong and Miju Kang and Carey Lisse and Dan Masters and Gary Melnick and Chi Nguyen and Roberta Paladini and Ji Yeon Seok and Volker Tolls and Michael Werner and Mike Zemcov},
      year={2026},
      eprint={2611.14640},
      archivePrefix={arXiv},
      primaryClass={astro-ph.GA},
      url={https://arxiv.org/abs/2611.14640}, 
}

@misc{bechtol2025darkenergysurveyyear,
      title={Dark Energy Survey Year 6 Results: Photometric Data Set for Cosmology}, 
      author={K. Bechtol and I. Sevilla-Noarbe and A. Drlica-Wagner and B. Yanny and R. A. Gruendl and E. Sheldon and E. S. Rykoff and J. De Vicente and M. Adamow and D. Anbajagane and M. R. Becker and G. M. Bernstein and A. Carnero Rosell and J. Gschwend and M. Gorsuch and W. G. Hartley and M. Jarvis and T. Jeltema and R. Kron and T. A. Manning and J. O'Donnell and A. Pieres and M. Rodríguez-Monroy and D. Sanchez Cid and M. Tabbutt and L. Toribio San Cipriano and D. L. Tucker and N. Weaverdyck and M. Yamamoto and T. M. C. Abbott and M. Aguena and A. Alarcón and S. Allam and A. Amon and F. Andrade-Oliveira and S. Avila and P. H. Bernardinelli and E. Bertin and J. Blazek and D. Brooks and D. L. Burke and J. Carretero and F. J. Castander and R. Cawthon and C. Chang and A. Choi and C. Conselice and M. Costanzi and M. Crocce and L. N. da Costa and T. M. Davis and S. Desai and H. T. Diehl and S. Dodelson and P. Doel and C. Doux and A. Ferté and B. Flaugher and P. Fosalba and J. Frieman and J. García-Bellido and M. Gatti and E. Gaztanaga and G. Giannini and D. Gruen and G. Gutierrez and K. Herner and S. R. Hinton and D. L. Hollowood and K. Honscheid and D. Huterer and N. Jeffrey and E. Krause and K. Kuehn and O. Lahav and S. Lee and C. Lidman and M. Lima and H. Lin and J. L. Marshall and J. Mena-Fernández and R. Miquel and J. J. Mohr and J. Muir and J. Myles and R. L. C. Ogando and A. Palmese and A. A. Plazas Malagón and A. Porredon and J. Prat and M. Raveri and A. K. Romer and A. Roodman and S. Samuroff and E. Sanchez and V. Scarpine and M. Smith and M. Soares-Santos and E. Suchyta and G. Tarle and M. A. Troxel and V. Vikram and A. R. Walker and J. Weller and P. Wiseman and Y. Zhang},
      year={2025},
      eprint={2501.05739},
      archivePrefix={arXiv},
      primaryClass={astro-ph.CO},
      url={https://arxiv.org/abs/2501.05739}, 
}
\end{document}